# A Network Theoretic Quantification of the Orbital Carrying Capacity

Yirui Wang[1], Pietro De Marchi[1], Massimiliano Vasile[1*]

[1*]Aerospace Centre of Excellence, , University of Strathclyde, 75 Montrose Street, Glasgow, G1 1XJ, UK.

*Corresponding author(s). E-mail(s): massimiliano.vasile@strath.ac.uk;
Contributing authors: yirui.wang@strath.ac.uk; pietro.de-marchi@strath.ac.uk;

**Abstract**

The growing population of anthropogenic space objects (ASOs) in Low Earth Orbit (LEO) has raised concerns about the long-term capacity of the orbital environment to host more objects. Hence the question of quantifying the orbital carrying capacity. In this paper we model the space environment as a complex network and we derive a system of equations tracking its average dynamical evolution. We will show that when the evolution of object size and mass is accounted for, in the absence of new launches, the population asymptotically converges towards zero, regardless of the initial value. Below a local instability threshold, the population decreases monotonically, whereas above this threshold, the population grows for a limited period of time, reaches a maximum and then asymptotically converges towards zero. Although the maximum can be very high and the increase can be quite fast, there is no divergence to infinity and runaway effect. Then, we will show that the interaction between regions of space plays a key role in driving the growth of the number of debris and the occurrence of collisions. Finally, from these two results we derive a definition of space carrying capacity and we show how different policies and regulations can affect the number of objects that can be hosted in a given region of space.

# 1 Introduction

The rapid growth of the new space economy, driven in part by commercial space activities and the deployment of mega-constellations, has raised concerns about the long-term sustainability of the space environment. Space activities introduce not only operational spacecraft but also upper stages, defunct satellites and fragments from collisions and explosions. These non-manoeuvrable objects pose collision risks to operational spacecraft, while further collisions can generate additional debris and increase the risks to future missions. As the population of Anthropogenic Space Objects (ASO) continues to grow, an important question is how to ensure the sustainable use of the increasingly congested space environment.

The concept of orbital carrying capacity provides a measure of assessing the limits of the space environment in terms of the populations it can sustain. Kessler and Cour-Palais [1] first described how collisions between space objects could generate additional fragments, increasing the likelihood of subsequent collisions, a phenomenon later known as the Kessler Syndrome. Subsequent studies investigated the conditions governing debris population stability. Kessler [2] investigated critical population densities based on the balance between collisional debris production and natural removal, while Talent [3] developed an analytical model of debris population evolution. Kessler and Anz-Meador [4] further distinguished between unstable and runaway regimes, showing that an increasing debris population may either approach a higher equilibrium or continue growing without a finite equilibrium under a maintained population of intact objects. More recently, the concept of orbital carrying capacity has been developed through source–sink models, with D'Ambrosio and Linares [5] identifying sustainable population configurations subject to equilibrium and stability constraints. Parker et al. [6] introduced the instantaneous Kessler capacity to quantify the maximum satellite population compatible with stable debris equilibria, assuming constant physical properties for each object species.

An important but largely overlooked aspect of these formulations is that collisional fragmentation changes not only the number of objects but also their physical properties, including size, mass and cross-section area. As early as 1992, Talent [3] recognised that the progressive reduction in object size through collisions could eventually suppress runaway population growth. Despite this early recognition, to the best of our knowledge, subsequent studies of orbital carrying capacity have predominantly relied on prescribed representative physical properties and constant coefficients governing population dynamics. The implications of the coupled evolution of object populations and their physical properties for the interpretation of orbital carrying capacity have therefore remained largely unexplored.

Models of the space environment can be broadly divided into object-based and population-based approaches. Object-based models, such as LEGEND [7], DELTA [8], MEDEE [9], SOLEM [10], LUCA [11], and SDM [12], describe the evolution of individual objects and their interactions, accounting for collisions, fragmentation and orbital decay. Population-based models, including source–sink formulations such as MOCAT-SSEM [13], describe the collective evolution of groups of objects through averaged production and removal rates. The latter are particularly suitable for carrying capacity analysis because they reduce computational requirements. However, reduced-order formulations often rely on prescribed representative physical properties or coefficients, which may not fully capture the feedback between collisional fragmentation, the changing physical properties of the debris population and its subsequent evolution.

Recently the authors introduced a different modelling approach by representing the space environment as a complex stochastic network, known as NESSY (NEtwork model for Space SustainabilitY) [14]. NESSY provides a nature way to combine a population-based network representation with stochastic descriptions of individual object properties and collision outcomes. NESSY has been recently validated against other established space environment evolution models such as MOCAT-MC developed by MIT [15] and LUCA2 developed by Technische Universität Braunschweig [11]. This modelling framework differs from traditional approaches to space environment modelling by enabling a direct and explicit representation of the interactions among different species of objects, allowing the identification of communities with similar characteristics and the assessment of their influence on the overall environment. It also differs from previous applications of network theory to the space environment [16], as the evolutionary equations are derived directly from the underlying network structure.

In NESSY, the space environment is represented by a network of $n$ nodes, where each node corresponds to a population of objects belonging to a given class within a specific altitude shell and inclination interval, and interactions between nodes are described through stochastic links. Four classes of space objects are considered: payloads ($P$), upper stages ($U$), fragments ($F$), and non-manoeuvrable satellites ($N$), as illustrated in Figure 1. Each combination of altitude shell and inclination interval is referred to as a site. The population of objects of species $S \in \{P, U, F, N\}$ in node $i$ at time $t_k$ is $x_{S_i}(t_k)$, and evolves through multiple processes including collisions, explosions, atmospheric decay, post-mission disposal, the end of operational lifetimes, and new launches. If $\mathbf{X}_k = [x_{S_1}(t_k), ..., x_{S_i}(t_k), ..., x_{S_n}(t_k)]^T$ is the vector containing the number of objects of each species in each node, then the evolutionary equations of the network can be written in compact form as [14]:

$$\mathbf{X}_{k+1} = \mathbf{X}_k + f(\mathbf{X}_k) + \mathbf{\Delta}(\mathbf{X}_k) + \mathbf{\Lambda}(t_k), \tag{1}$$

where $f(\mathbf{X}_k)$ contains all natural dynamics processes that produce a flow of objects from one region to another, $\Delta(\mathbf{X}_k)$ contains all stochastic jump processes that change the number of objects in a region of space (e.g. collisions and explosions), while $\mathbf{\Lambda}(t_k)$ contains all time dependent terms, such as launch traffic [14].

The stochastic differential equations governing the evolution of the network capture a variety of physical effects and interactions between resident objects and orbital regions. However, multiple Monte Carlo simulations are required to capture a sufficient number of realisations of the evolution of the environment, resulting in a substantial computational cost. In this work, we derive an averaged system of equations from NESSY to provide a computationally efficient description of population mean evolution and quantify the orbital carrying capacity. The proposed equations account for the evolution of the average physical properties of the objects and their effects on collision rates and orbital decay. We first compare the averaged equations with the full stochastic simulations to assess the influence of evolving the physical properties on long-term population predictions. We then investigate the dynamics of an isolated orbital region in the absence of new launches, distinguishing between initial population instability and runaway growth. Semi-analytical solutions are derived to characterise the magnitude and timescale of population growth and the sustained risk to satellite operations. We extend the analysis to interacting orbital regions and characterise the boundaries separating stable and unstable population evolution. Finally, we investigate how mitigation and remediation measures can alter the orbital carrying capacity and how network interactions can inform the prioritisation of debris removal targets.

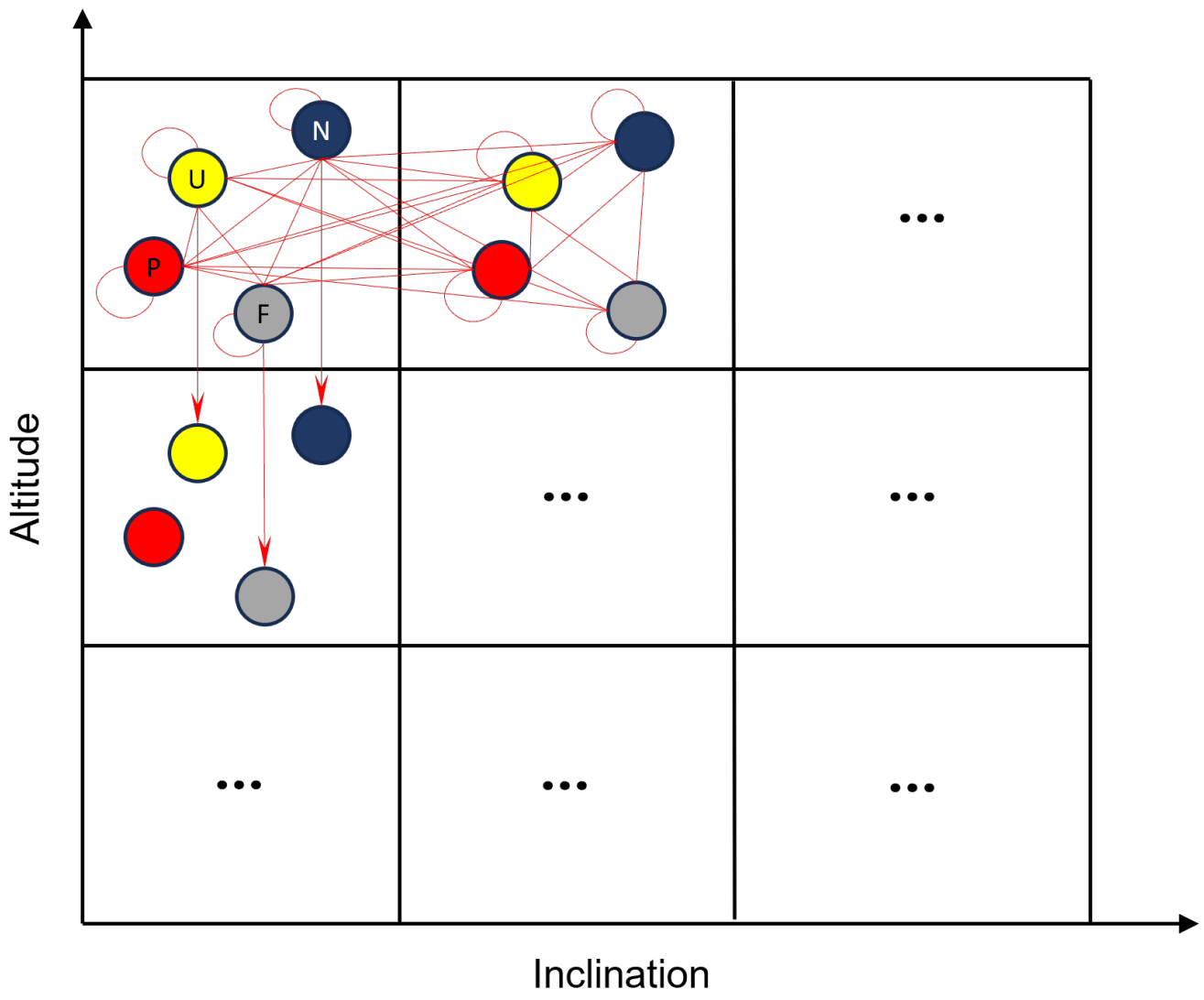

**Fig. 1**: NESSY Network model structure.

# 2 Results

Current approaches to quantify the critical, or maximum, number of objects in space, model the average, or expected, evolution of the environment and rely on the general assumption that the average physical properties of those objects remain unchanged over time. However, from numerical experiments, with our space environment model, we have observed that this assumption is not verified unless new objects are injected into space. If this happens the evolution of the space environment is driven also by the rate at which new objects are injected and thus the question changes from how many objects can be placed into space to at which rate objects can be added or removed.

Consider, in fact, the population of resident objects in Low Earth Orbit (LEO), between 200 to 2200 km, at the beginning of 2023, obtained from SatCat TLEs [17] and ESA DISCOS [18], and propagate this population forward in time for 100 years without no new additions. Figure 2a shows the observed evolution of the cross-section of different species of objects over 100 years of propagation with NESSY, averaged over 200 Monte Carlo runs. The average cross-section areas of upper stages, payloads

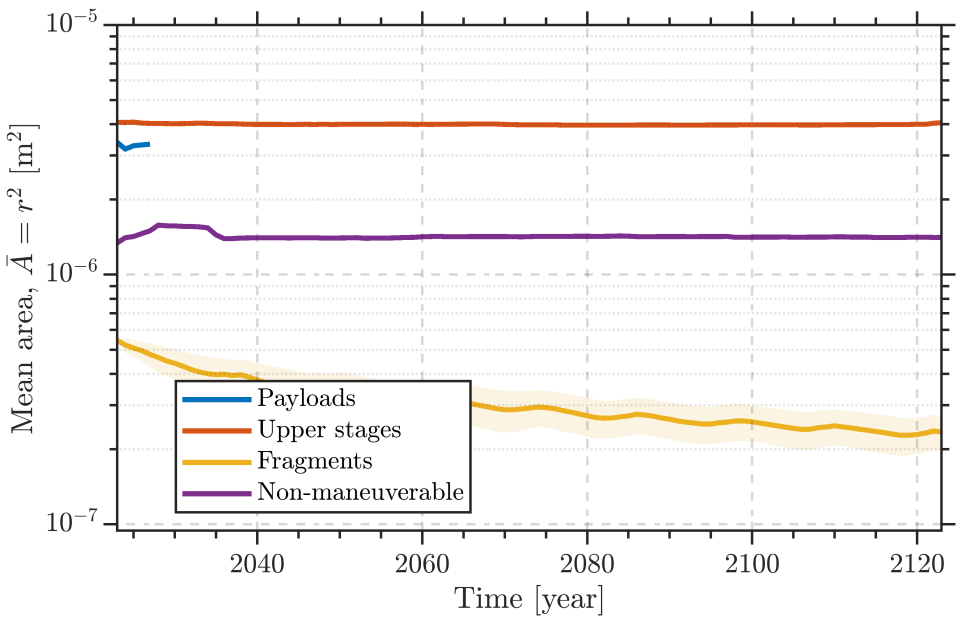

(a) Evolution of the mean cross-sectional area of all NESSY classes over 100 years.

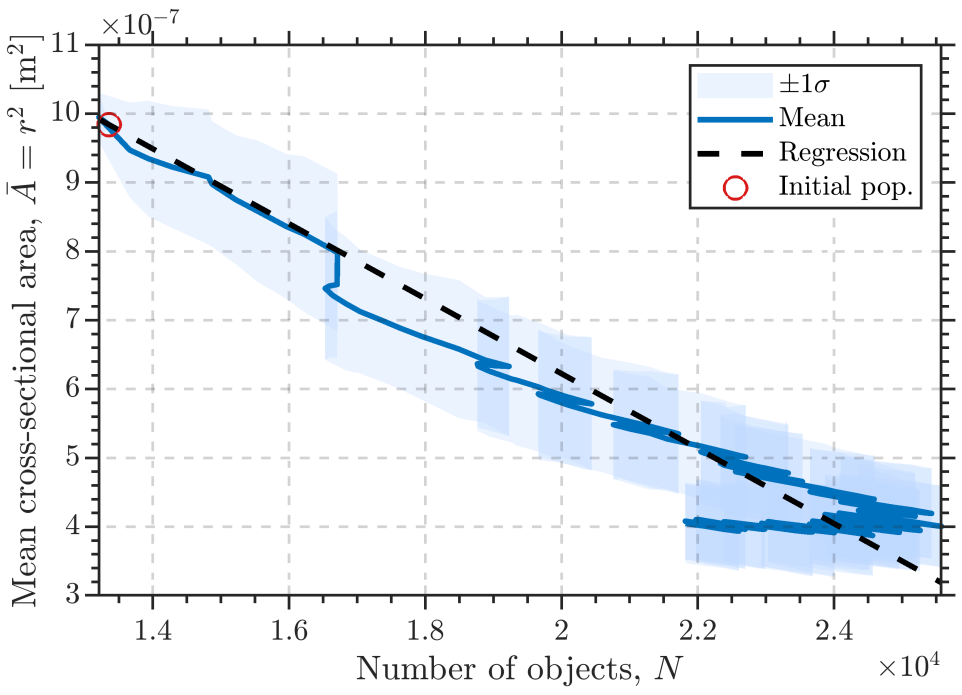

(b) Evolution of the mean cross-sectional area for the fragment population, over 250 years of simulation, against the number of objects.

**Fig. 2**: Evolution of the mean cross-sectional area by class over 200 Monte Carlo runs. The shaded region represents the Monte Carlo variation computed by NESSY.

and defunct satellites remain nearly constant throughout the simulation, while the cross-section areas of fragments show a gradual decrease, particularly during the initial few decades. Figure 2b reports instead the evolution of the mean cross-section area against the number of objects for the fragments population, over 250 years of the same simulation.

This observation suggests that the calculation of the expected number of objects in space needs to take into account the variation of their physical properties. However, deriving the expected value from an ensemble of runs of a full scale environment model, is computationally expensive and cannot be used to develop a simple analytical expression of the maximum admissible number of objects. On the other hand, while existing source-sink or particle-in-a-box can be used to derive an analytical expression of the capacity, they do not account for the evolution of the physical properties of the objects or track the expected value of a corresponding stochastic model. Hence, unlike common source-sink or particle-in-a-box models, in the following, we obtain the dynamic equations for the expected number of objects, directly from the full scale stochastic equations driving the evolution of our network model. We will show that this approach has two key advantages: it accurately reproduces the evolution of the expected value at a fraction of the computational cost and allows an analytical quantification of the space carrying capacity that accounts for the variation of the physical properties of the objects and the mutual influence of different orbital regions.

## 2.1 Average Network Dynamics

In the absence of new launches, the expected value of the number of objects given by stochastic equations (1) can be computed by propagating the following set of deterministic system equations:

$$\hat{\mathbf{X}}(t_{k+1}) = \hat{\mathbf{X}}(t_k) + \left(\mathbf{A}(t_k) + \mathbf{D}\left(t_k\right) + \mathbf{K}(t_k)\right)\hat{\mathbf{X}}(t_k)\Delta t \tag{2}$$

where $\mathbf{A}(t_k)$, $\mathbf{D}(t_k)$, and $\mathbf{K}(t_k)$ contain the coefficients describing the net changes in the population of each node due to the atmospheric decay, collision and Disposal (PMD), respectively. The coefficients in each matrix are time-dependent and determined by the physical properties of the resident objects at time $t_k$. Specifically, matrix $\mathbf{A}(t_k)$ is affected by the average area to mass ratio of each node, and matrix $\mathbf{D}(t_k)$ is affected by both average cross section area and average mass of each node. The cross-sectional area affects the collision rate, whereas the mass affects the number of new fragments generated per collision. The detailed derivation of Eq. (2) from Eq. (1) is provided in section 5.1.1.

For each individual object, the cross-sectional area, mass, and area-to-mass ratio are related to each other. For example, given the cross-sectional area and material density of an object, its mass can be determined, and its area-to-mass ratio can then be calculated from its cross-sectional area and mass. However, these relationships do not directly extend to the average properties of a node containing objects with different physical properties, since the expectation of a nonlinear function is generally not equal to the function evaluated at the expected value, i.e., $\mathbb{E}[f(\mathbf{Y})] \neq f(\mathbb{E}[\mathbf{Y}])$. Specifically, the average mass cannot generally be determined from the average cross-sectional area, even assuming constant material density, due to the distribution of object sizes. Similarly, the average area-to-mass ratio is generally not equal to the ratio of the average cross-sectional area to the average mass. Therefore, three separate evolution equations are introduced for the average radius $\hat{\mathbf{R}}$, mass $\hat{\mathbf{M}}$, and area-to-mass ratio $\hat{\mathbf{AM}}$ of each node. These properties are updated at each propagation step as follows:

$$\begin{aligned}
\hat{\mathbf{R}}(t_{k+1}) &= \left[\left(\mathbf{I} + \left(\mathbf{A} + \mathbf{K}\right)\Delta t\right)\left(\hat{\mathbf{X}}(t_k) \odot \hat{\mathbf{R}}(t_k)\right) + \mathbf{D}_R(t_k)\hat{\mathbf{X}}(t_k)\Delta t\right] \oslash \hat{\mathbf{X}}(t_{k+1}) \\
\hat{\mathbf{M}}(t_{k+1}) &= \left[\left(\mathbf{I} + \left(\mathbf{A} + \mathbf{K}\right)\Delta t\right)\left(\hat{\mathbf{X}}(t_k) \odot \hat{\mathbf{M}}(t_k)\right) + \mathbf{D}_M(t_k)\hat{\mathbf{X}}(t_k)\Delta t\right] \oslash \hat{\mathbf{X}}(t_{k+1}) \\
\hat{\mathbf{AM}}(t_{k+1}) &= \left[\left(\mathbf{I} + \left(\mathbf{A} + \mathbf{K}\right)\Delta t\right)\left(\hat{\mathbf{X}}(t_k) \odot \hat{\mathbf{AM}}(t_k)\right) + \mathbf{D}_{AM}(t_k)\hat{\mathbf{X}}(t_k)\Delta t\right] \oslash \hat{\mathbf{X}}(t_{k+1})
\end{aligned} \tag{3}$$

where the terms $\mathbf{D}_R(t_k)\hat{\mathbf{X}}(t_k)$, $\mathbf{D}_M(t_k)\hat{\mathbf{X}}(t_k)$, and $\mathbf{D}_{AM}(t_k)\hat{\mathbf{X}}(t_k)$ represent the total radius, mass, and area-to-mass ratio of newly generated fragments, respectively. Here, $\odot$ and $\oslash$ denote element-wise multiplication (Hadamard product) and element-wise division, respectively. The derivation of Eqs. (3) can be found in section 5.1.1.

Figure 3 compares the population evolution predicted by stochastic equations (1) and system equations (2), where the solid blue curves represents the average population over 200 runs. It can be seen that (2) well capture the expected value of (1). The main discrepancy is in the upper stages due to the variety of sizes in the current population. The evolution of the fragments is particularly well captured by the systems equations with a final population which is comparable with the average returned by NESSY.

If we now assume that $\mathbf{A}(t_k) = \mathbf{A}(t_0)$, $\mathbf{D}(t_k) = \mathbf{D}(t_0)$, and $\mathbf{K}(t_k) = \mathbf{K}(t_0)$ we obtain the result in Figure 4. Since the atmospheric decay rate depends on both physical properties and solar activity, we use its average over one solar cycle to remove the temporal variation associated with solar activity. In this case the system equations display an exponential increase of the expected number of fragments, which corresponds to an unstable environment subject to a runaway effect.

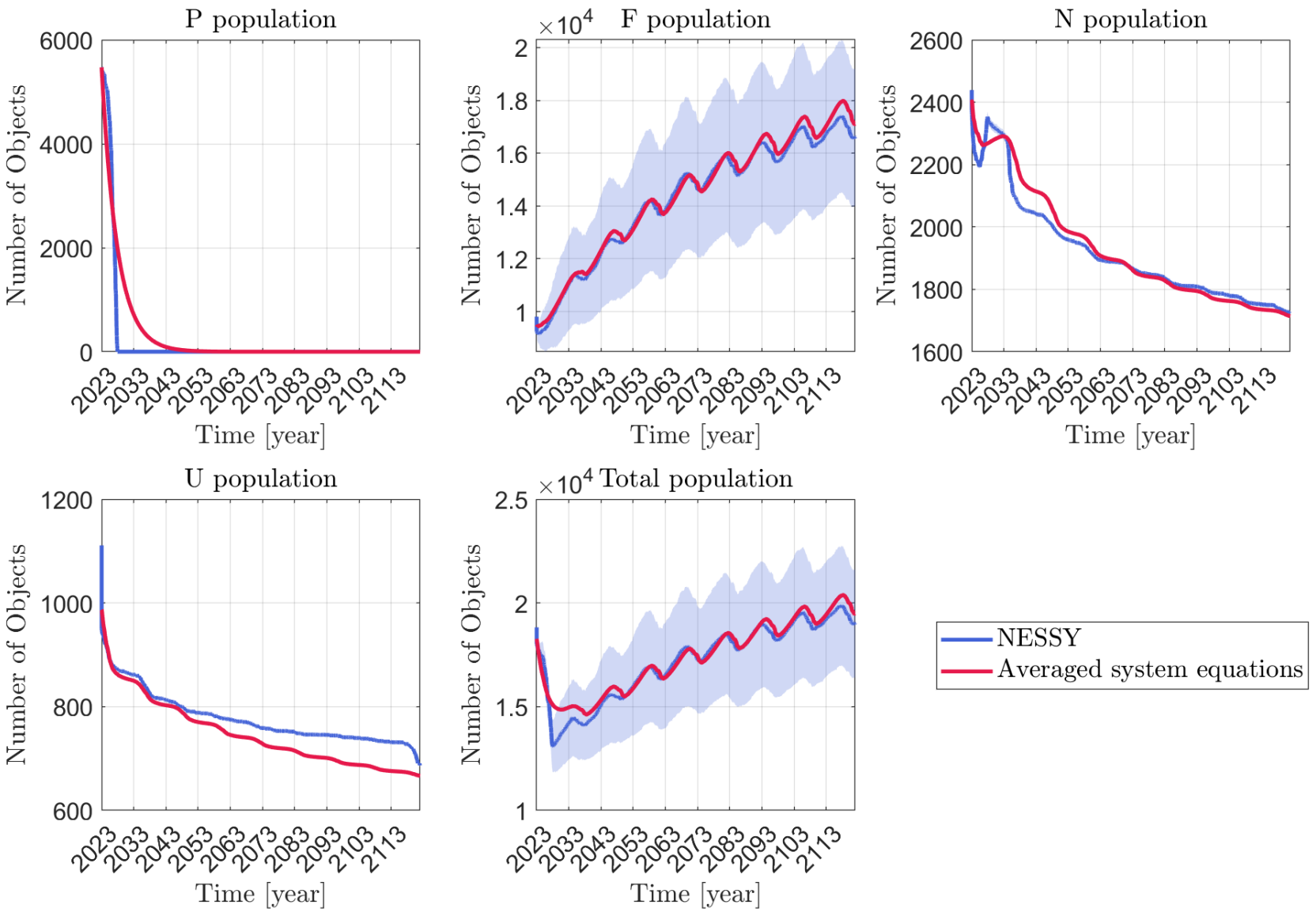

**Fig. 3**: Population evolution comparison between NESSY and system equations with variable coefficients

The system equations with variable coefficients provide a prediction of the expected number of objects much faster than the full stochastic equations but still at a higher cost than the system equations with constant coefficients. For the network discretisation with altitude bins of 100 km and inclination bins of 180°, the constant-coefficient formulation requires approximately 12 s, while the variable-coefficient formulation requires approximately 13 min. Although the variable-coefficient model is around 65 times slower than the constant-coefficient version, it remains substantially faster than the full NESSY stochastic simulations, which needs around 2.38 hours with for completing 200 Monte Carlo simulations, making it a practical compromise between computational efficiency and modelling fidelity. Note that the full NESSY simulations were performed using parallel computing on a 50-core workstation, whereas the system equation simulations were performed without parallel computing. The reduced computational cost allows the orbital carrying capacity to be evaluated based on a wide range of initial population distributions and environmental conditions, where performing the same analysis with the full stochastic model would require a large number of Monte Carlo simulations and substantially more computational time.

The comparison between the variable- and constant-coefficient cases highlights that accounting for the evolution of physical properties can lead to substantial different long-term evolution behaviours and open the question on the asymptotic evolution of the environment for infinite times. To this end we first lump the whole environment into a single node and then study its theoretical asymptotic evolution for different initial populations.

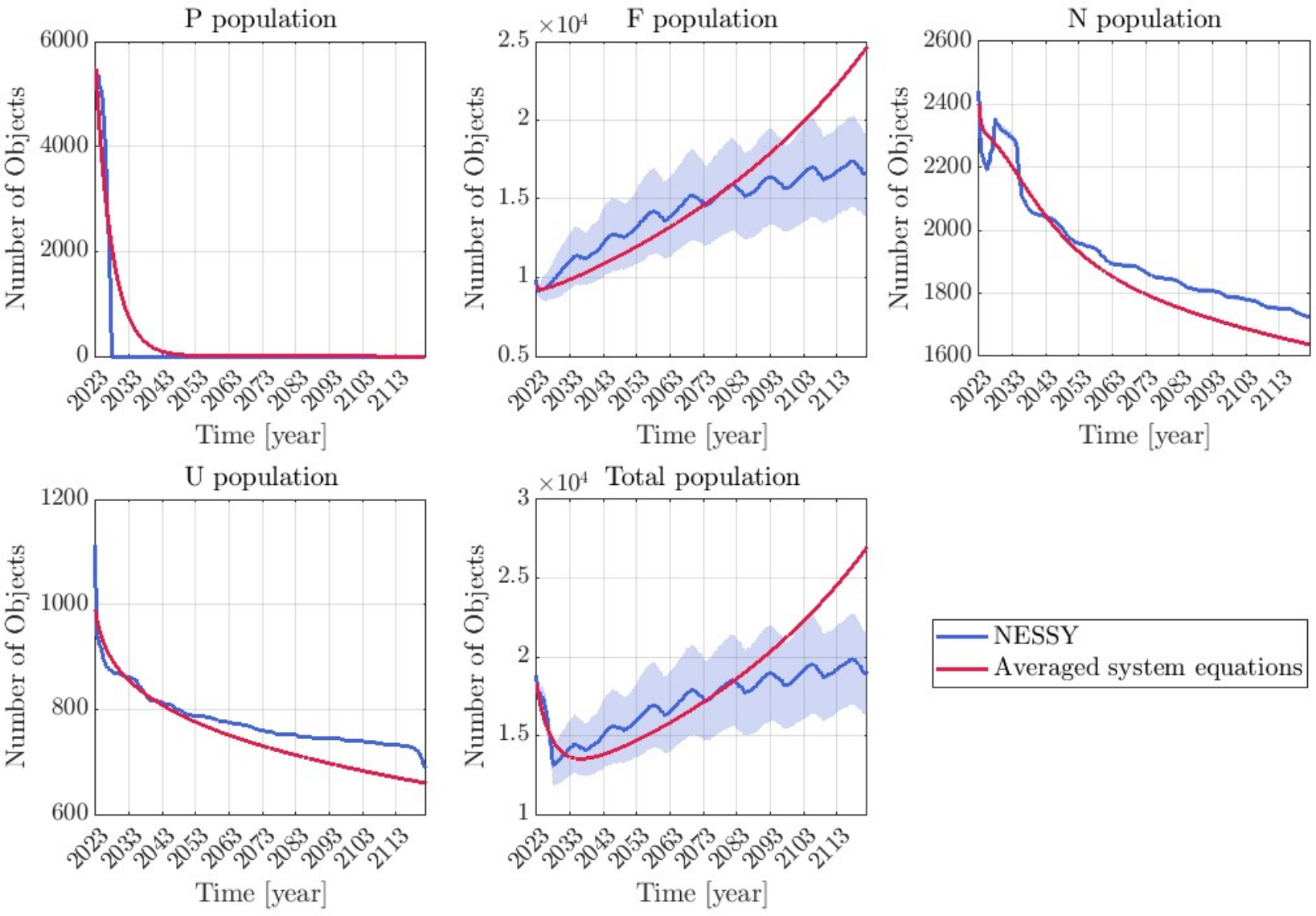

**Fig. 4**: Population evolution comparison between NESSY and system equations with constant coefficients

## 2.2 Asymptotic Evolution of a Single Orbital Region

The average dynamics of node $S_i$, as a component of the general system equations in Eq. (2) can be expressed as

$$\hat{x}_{S_i}(t_{k+1}) = \hat{x}_{S_i}(t_k) + \left( \mathbf{A}^{S_i} + \hat{\mathbf{X}}^T \mathbf{B}^{S_i} + \hat{\mathbf{X}}^T \mathbf{C}^{S_i} + \mathbf{K}^{S_i} \right) \hat{\mathbf{X}} \Delta t \tag{4}$$

where $\mathbf{B}^{S_i}$, $\mathbf{C}^{S_i}$ and $\mathbf{K}^{S_i}$ contain the coefficients describing the net changes in the population of node $S_i$ due to self-collisions, cross-collisions and PMD, respectively. The detailed expressions are provided in Eq. (89), Eq. (90) and Eq. (91).

For the single-node analysis, we introduce three simplifying assumptions. First, only the fragment population is considered, with interactions between orbital regions and PMD neglected. Second, the fragment population is represented by an equivalent fragment whose cross-sectional area equals the average cross-sectional area of the population, and its material density $\rho_m$ remains constant. Third, a simplified geometry is adopted, with cross-sectional area $A = L^2$ and volume $V = L^3$. Under these assumptions, the average mass is approximated as $m = \rho_m A^{3/2}$, and the average area-to-mass ratio can also be estimated from $A$. Thus, the three physical property evolution equations in Eq. (3) can be reduced to a single equation for the average cross-sectional area.

Specifically, in Eq. (4), the matrix $\mathbf{A}^{S_i}$ reduces to a scaler $a$ representing the decay rate of node itself. The matrix $\mathbf{B}^{S_i}$ reduces to a scaler $b$ representing the net population change coefficient due to self-collisions. The cross-collision contribution $\hat{\mathbf{X}}^T \mathbf{C}^{S_i} \hat{\mathbf{X}} = 0$ as interactions with other orbital regions are neglected. PMD contribution $\mathbf{K}^{S_i} \hat{\mathbf{X}} = 0$ due to the absence of the payloads and non-manoeuvrable satellites. Hence, Eq. (4) reduces to

$$\Delta x = ax\Delta t + bx^2 \Delta t \tag{5}$$

For the asymptotic analysis, Eq. (5) is rewritten in a continuous form, yielding an equation analogous in form to the Verhulst model in ecology [19]:

$$\dot{x} = ax + bx^2 \tag{6}$$

where coefficient $a$ is the rate of decay per unit time and object, derived from the time derivative of orbital energy due to atmospheric drag, following the methodology described in Section 5.1.1. Substituting the average mass $m = \rho_m A^{3/2}$ into Eq. (76) yields

$$a = -\frac{a_{SMA}^2 \rho C_d v^3 A^{-1/2}}{(a_{SMA} - R_\oplus - h_{min})\rho_m \mu} = -K_a A^{-1/2} \tag{7}$$

where the atmospheric density $\rho$ is assumed constant and fixed at its initial value. $K_a$ collects all the terms independent from area $A$ in the coefficient $a$, and it is time-independent. $a_{SMA}$ is the average semi-major axis, and $v = \sqrt{\mu / a_{SMA}^3}$. Coefficient $b$ represents the net contribution of self-collisions to the population per unit time and per squared object. Substituting the expression of collision rate (66) yields

$$\begin{aligned} b &= \frac{\tau(\zeta - 2)}{x^2} \\ &= \frac{\Delta v_c A}{V} \left[ 0.1(2\rho_m A^{3/2})^{3/4} \left( L_c^{-1.71} - (2\sqrt{A})^{-1.71} \right) - 2 \right] \\ &= K_b A^{17/8} f(A) - K_c A \end{aligned} \tag{8}$$

where $\tau$ represents the collision rate, $\zeta$ represents the number of new fragments generated per collision and $L_c$ represents the minimum length of the fragments considered in the simulation.

$$\begin{aligned} K_b &= \frac{\Delta v_c}{V} 0.1(2\rho_m)^{3/4} L_c^{-1.71} \\ K_c &= \frac{2\Delta v_c}{V} \\ f(A) &= 1 - \left( \frac{L_c}{2\sqrt{A}} \right)^{1.71} \end{aligned} \tag{9}$$

The fragment population at the next time step, $x(t_{k+1})$, can be decomposed into two components: the number of surviving original fragments, $x_{surv}(t_{k+1})$, and the number of new fragments generated by collisions, $x_{nf}(t_{k+1})$. where

$$
\begin{aligned}
x_{surv}(t_{k+1}) &= x + ax\Delta t - 2\tau\Delta t \\
x_{nf}(t_{k+1}) &= \tau\zeta\Delta t
\end{aligned} \tag{10}
$$

The average cross-sectional area at the next time step is therefore given by

$$
A(t_k + 1) = \frac{A(t_k)x_{surv}(t_{k+1}) + \hat{A}_{nf}(t_k)x_{nf}(t_{k+1})}{x(t_{k+1})} \tag{11}
$$

where $\hat{A}_{nf}$ represents the averaged cross-section area of new generated fragments, and a detailed derivation is provided in Eq. (123). Note that $\hat{A}_{nf}$ is a function of current cross-section area $A$, as we assume that the maximum size of the newly generated fragments is $\sqrt{A}$. Substituting Eq. (10) into Eq. (11), the variation in cross-section area after $\Delta t$ yields

$$
\Delta A = \frac{A(x + ax\Delta t - 2\tau\Delta t) + \hat{A}_{nf}\zeta\tau(x)\Delta t}{x + ax\Delta t + (\zeta - 2)\tau(x)\Delta t} - A = \frac{(\hat{A}_{nf} - A)\zeta\tau(x)\Delta t}{x + ax\Delta t + (\zeta - 2)\tau(x)\Delta t} \tag{12}
$$

Taking the limit as $\Delta t \to 0$, we obtain the continuous form evolution equation for the average cross-sectional area

$$
\dot{A} = \lim_{\Delta t \to 0} \frac{\Delta A}{\Delta t} = \frac{(\hat{A}_{nf} - A)\zeta\tau(x)}{x} = K_b(\hat{A}_{nf} - A)A^{17/8}f(A)x \tag{13}
$$

In summary, the evolution of the fragment population $x$ and its average cross-sectional area $A$ in a single-node system is governed by the following coupled differential equations:

$$
\begin{cases}
\dot{x} &= -K_a A^{-1/2}x + \left[K_b A^{17/8} f(A) - K_c A\right] x^2 \\
\dot{A} &= K_b(\hat{A}_{nf} - A)A^{17/8} f(A)x
\end{cases} \tag{14}
$$

Now because the cross sectional area would be changing even when the population is stationary, the only equilibrium is the origin. Furthermore, if the initial value of the derivative $\frac{dx}{dt}$ is positive the population grows, even quite rapidly, until a maximum value beyond which the effect of the progressive decrease if $A$ leads the collision term to contract and the decay term to expand and the derivative $\frac{dx}{dt}$ to become negative. Hence, the population reaches a maximum and then decreases asymptotically towards 0.

We consider multiple initial populations ranging from $1 \times 10^3$ to $1 \times 10^5$, with increments of $1 \times 10^4$. The initial physical parameters, including the average cross-sectional area and average mass, are calculated from the fragment population in 2023. All objects in the initial population are assumed to be distributed across the altitude shells from 200 km to 800 km. Figure 5 presents the evolution of the population and the average cross-sectional area in a one-node system by integrating Eq. (14). Simulation results proved that for an initial number of objects beyond a certain level the population grows for a limited period of time and then asymptotically converges towards 0. The maximum can be very high and the increase can be quite fast but asymptotically it would not diverge to infinity.

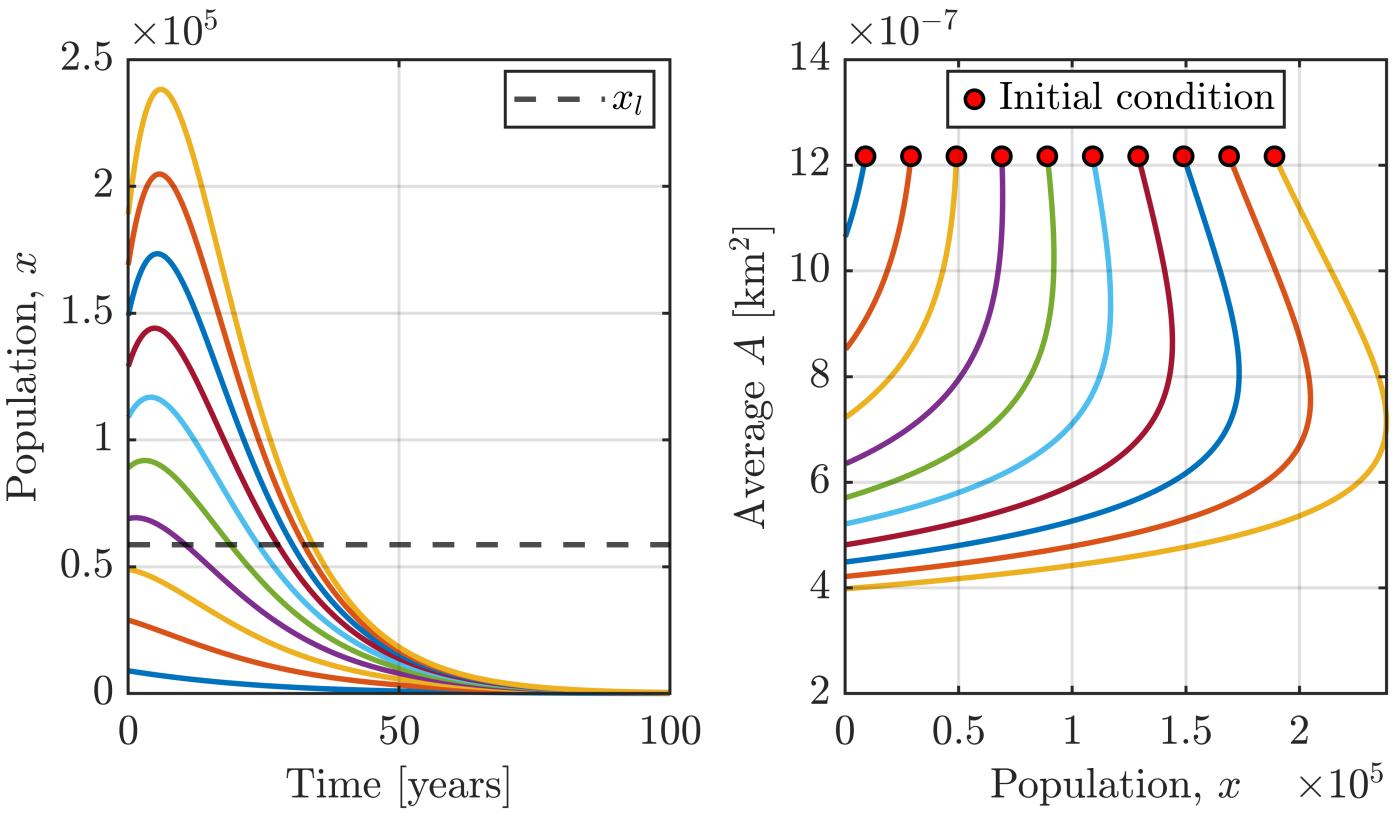

**Fig. 5**: Population evolution and average cross-section area evolution of a one-node system, together with the $x_l$ threshold computed in Equation 17.

Lemma 1 and Theorem 1 are established for asymptotic behaviour and no-runaway effect of the fragment population, respectively, with detailed mathematical derivations and proofs provided in the Methods section 5.2.

**Lemma 1** (Asymptotic Evolution Lemma) For the single-node system with $A(t) \geq A_{\min} > 0$, $b(A) \geq 0$, and decay rate $a(A) \geq a(A_{\min})$, we have

$$\lim_{t\to\infty} A(t) = A_\infty > A_{\min}, \qquad \lim_{t\to\infty} x(t) = 0. \tag{15}$$

**Theorem 1** (No-runaway Theorem) *Under the conditions of Lemma 1, the fragment population remains bounded for all time:*

$$\sup_{t \geq 0} x(t) < \infty. \tag{16}$$

### 2.2.1 Limit $x_l$

The dynamics in Eqs. (14) presents a monotonically decreasing cross-section area, regardless of the initial number of objects, but a variation of the number of objects that changes sign from negative to positive for $x$ above a limit value $x_l$. Specifically, $\dot{x}(t_0) < 0$ when $x(t_0) < x_l$, whereas $\dot{x}(t_0) > 0$ when $x(t_0) > x_l$. For the single-node system, $x_l$ can be derived analytically as follows:

$$x_l = -\frac{K_a A^{-1/2}}{K_b A^{17/8} f(A) - K_c A} = \frac{K_a}{K_b A^{21/8} f(A) - K_c A^{3/2}} \tag{17}$$

When the initial population exceeds the local growth threshold $x_l$, the fragment population shows a transient growth, reaching a maximum before eventually declining to zero. Conversely, when the initial population is below $x_l$, the fragment population decreases monotonically towards zero. The maximum population $x_{\max}$ and the corresponding time $t_{\max}$ provide complementary measures of transient debris growth. In the absence of new launches, these quantities indicate how large the debris population may become and when its maximum is reached.

### 2.2.2 Semi-analytical solution of $x_{\max}$

To eliminate the explicit dependence on time, we apply the chain rule for Eq. (14)

$$\frac{dx}{dA} = \frac{-K_a A^{-1/2} x + \left[ K_b A^{17/8} f(A) - K_c A \right] x^2}{K_b (\hat{A}_{nf} - A) A^{17/8} f(A) x} \tag{18}$$

for $x > 0$, this expression simplifies to

$$\frac{dx}{dA} - P(A)x = Q(A) \tag{19}$$

where

$$P(A) = \frac{K_b A^{17/8} f(A) - K_c A}{K_b (\hat{A}_{nf} - A) A^{17/8} f(A)}, \qquad Q(A) = -\frac{K_a}{K_b (\hat{A}_{nf} - A) A^{21/8} f(A)}. \tag{20}$$

Eq. (19) is a first-order linear differential equation for $x$ as a function of $A$. This transformation is valid for $x > 0$ and $A \neq \bar{A}_{nf}$. And the analytical solution of Eq. (19) is

$$x(A) = e^{\int_{A_0}^{A} P(s)\, ds} \left[ x_0 + \int_{A_0}^{A} Q(u) e^{-\int_{A_0}^{u} P(s)\, ds} du \right]. \tag{21}$$

where the initial condition $x_0 = x(A_0)$. Eq. (21) provides a semi-analytical relationship between the debris population and its average cross-sectional area, subject to the initial conditions $x_0$ and $A_0$.

The maximum debris population is reached when its growth rate becomes zero:

$$\dot{x}(t_{\max}) = 0. \tag{22}$$

Substituting this condition into the population equation gives

$$-K_a A_{\max}^{-1/2} x_{\max} + \left[ K_b A_{\max}^{17/8} f(A_{\max}) - K_c A_{\max} \right] x_{\max}^2 = 0. \tag{23}$$

for a nonzero population, we have

$$x_{\max} = \frac{K_a}{K_b A_{\max}^{21/8} f(A_{\max}) - K_c A_{\max}^{3/2}} \tag{24}$$

where the corresponding $A_{\max}$ can be determined by substituting Eq. (21) into Eq. (24):

$$e^{\int_{A_0}^{A_{\max}} P(s)\, ds} \left[ x_0 + \int_{A_0}^{A_{\max}} Q(u) e^{-\int_{A_0}^{u} P(s)\, ds} du \right] - \frac{K_a}{K_b} A_{\max}^{-21/8} = 0. \tag{25}$$

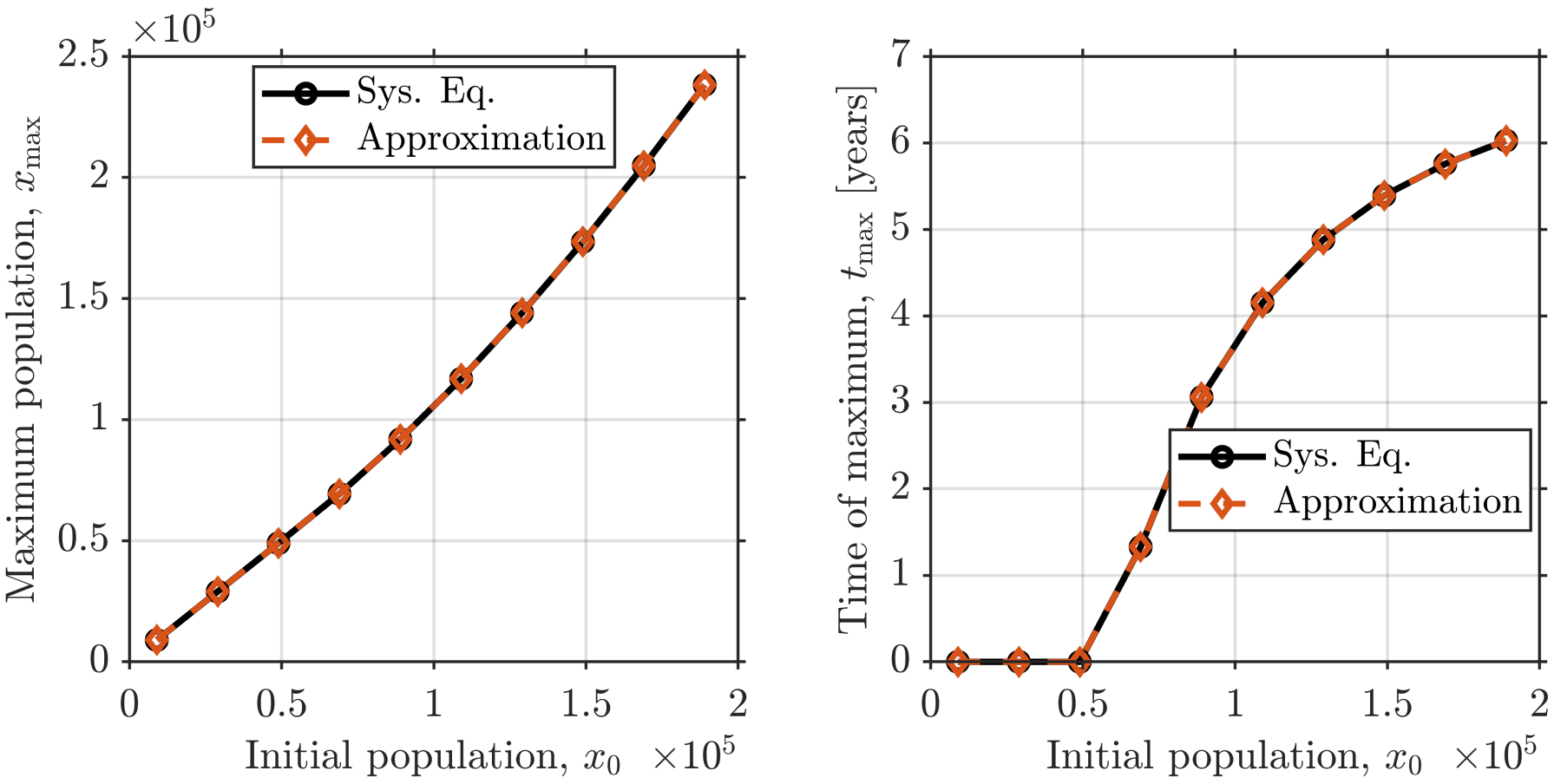

**Fig. 6**: Comparison of the maximum population (left panel $x_{\max}$) and occurrence time (right panel $t_{\max}$) computed with the numerical integration of the system equations and the analytical approximation. System propagation for the 200-800 km altitude range.

Eq. (25) is a nonlinear scalar equation for $A_{\max}$, which can be solved numerically using a root-finding method. Once $A_{\max}$ is determined, the maximum fragment population follows directly from Eq. (24).

### 2.2.3 Semi-analytical solution of characteristic times

From the second equation in Eq. (14), the differential time interval can be expressed as

$$dt = \frac{dA}{K_b(\hat{A}_{nf} - A)A^{17/8}f(A)x}. \tag{26}$$

Substituting the expression for $x(A)$ from Eq. (21), and integrating from the initial average cross-sectional area $A_0$ to its value $A_{\max}$ at the time of maximum debris population, we obtain

$$t_{\max} = \int_{A_0}^{A_{\max}} \frac{1}{K_b(\hat{A}_{nf} - A)A^{17/8}e^{\int_{A_0}^{A} P(s)\,ds}\left[x_0 + \int_{A_0}^{A} Q(u)e^{-\int_{A_0}^{u} P(s)\,ds}du\right]f(A)}\,dA. \tag{27}$$

Figure 6 compares the semi-analytical predictions of the maximum fragment population with the numerical solutions of the system equations for different initial populations against the approximation of Eq. (24) and Eq. (27). The predicted maxima are consistent with the peaks of the numerical trajectories, with both the maximum population and the time at which it occurs increasing as the initial population increases. Both methods agree about that the occurrence time of the maximum doesn't monotonically increase with the initial population.

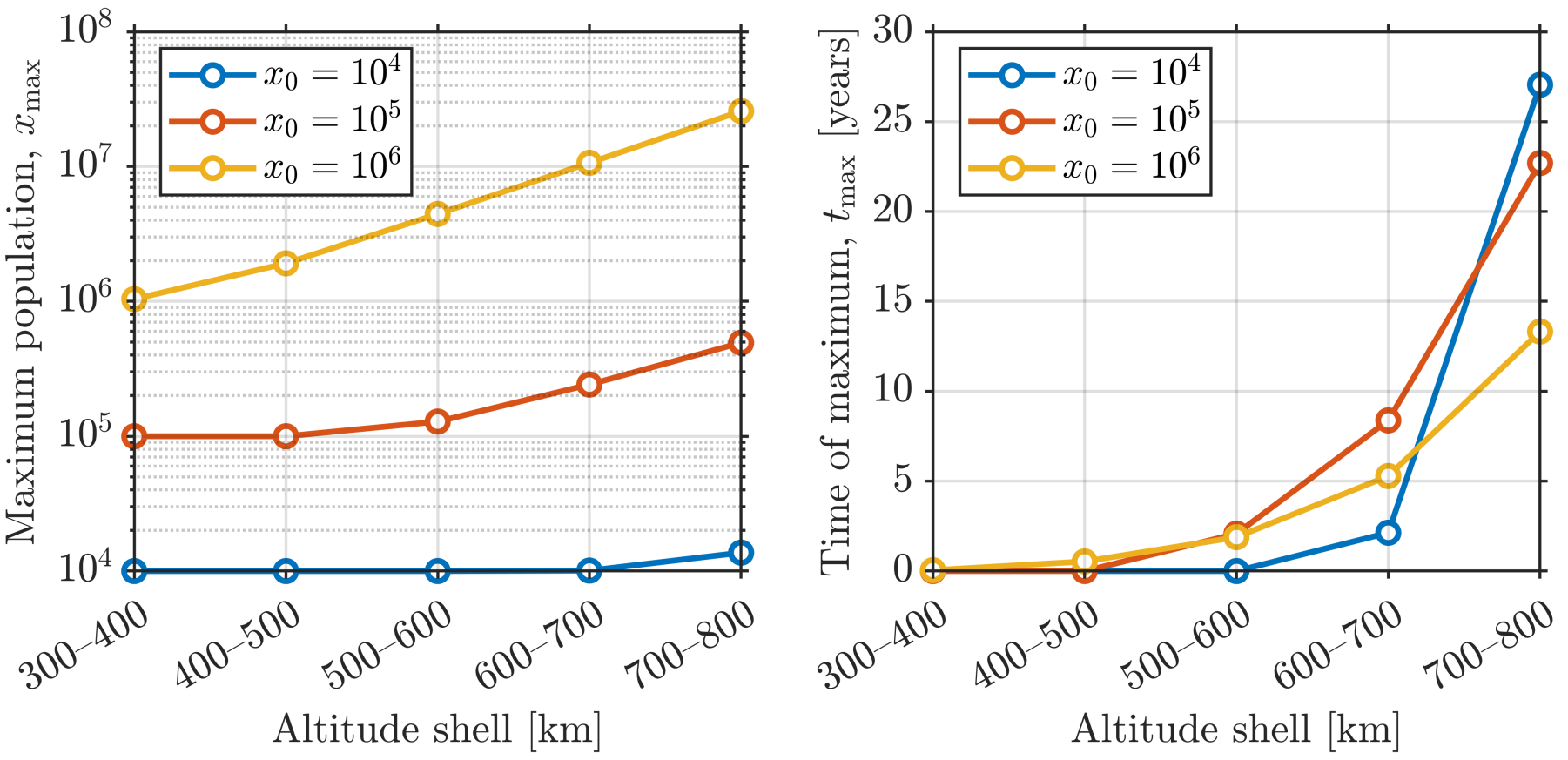

**Fig. 7**: Sensitivity analysis of the altitude shells for different initial populations, for the maximum of the population and time of maximum occurrence, computed with the analytical approximation method.

To characterise the timescale of the asymptotic evolution, we consider, as an example, the time required for the fragment population to decrease to half of its initial value, $x_0/2$. Substituting $x = x_0/2$ into Eq. (21) yields

$$\frac{x_0}{2} = e^{\int_{A_0}^{A} P(s)\,ds} \left[ x_0 + \int_{A_0}^{A} Q(u) e^{-\int_{A_0}^{u} P(s)\,ds} du \right]. \tag{28}$$

Using a root-finding method, the average cross-sectional area $A_{x_0/2}$ corresponding to half the initial population is determined. The time required for the population to decrease to $x_0/2$ can then be obtained by integrating Eq. (26) from $A_0$ to $A_{x_0/2}$.

### 2.2.4 Semi-analytical solution of cumulative number of collisions

Although the fragment population asymptotically converges towards zero, its transient growth still poses risks to satellite operations. The expected cumulative number of collisions over a given operational lifetime provides a measure of the sustained risk to satellite operations.

In the absence of CAM, the instantaneous collision rate between a satellite and fragments is given by

$$\tau(t) = \frac{x(t) \left( \sqrt{A(t)} + \sqrt{A_{sc}} \right)^2 v_c}{V}, \tag{29}$$

where $A_{sc}$ represents the cross-sectional area of the satellite. The expected cumulative collision events over the operational lifetime $T_L$ is defined as

$$H = \int_0^{T_L} \tau(t)\,\mathrm{d}t \tag{30}$$

Substituting the equation of $\dot{A}$ in Eq. (13) and Eq. (29) in Eq. (30) yields

$$H = \int_{A_0}^{A(T_L)} \frac{\tau(A)}{g(A)x(A)}\,\mathrm{d}A = \frac{v_c}{V} \int_{A_0}^{A(T_L)} \frac{\left(\sqrt{A(t)} + \sqrt{A_{sc}}\right)^2}{g(A)}\,\mathrm{d}A \tag{31}$$

where $\dot{A} = g(A)x$. The details of $g(A)$ can be found in Eq.(13).

Furthermore, by expanding the collision cross-sectional area, the cumulative number of collisions can be expressed as

$$H = \frac{v_c}{V}\left[I_1 + 2\sqrt{A_{sc}}I_2 + A_{sc}I_3\right], \tag{32}$$

where

$$I_1 = \int_{A_0}^{A(T_L)} \frac{A}{g(A)}\,\mathrm{d}A, \qquad I_2 = \int_{A_0}^{A(T_L)} \frac{\sqrt{A}}{g(A)}\,\mathrm{d}A, \qquad I_3 = \int_{A_0}^{A(T_L)} \frac{1}{g(A)}\,\mathrm{d}A \tag{33}$$

The upper integration limit $A(T_L)$ can be determined by solving

$$\int_{A_0}^{A(T_L)} \frac{1}{g(A)x(A)}\,\mathrm{d}A = T_L \tag{34}$$

The collisions with non-trackable debris that result in a loss of manoeuvrability are represented as small collisions. Following Ref. [20], a small-collision factor of $\kappa = 5.3$ is adopted, assuming that 20% of collisions with debris between 1 and 10 cm lead to a loss of manoeuvrability. Assuming that such collisions follow a non-homogeneous Poisson process, the probability of a satellite losing its manoeuvrability due to small collisions over its mission lifetime is given by

$$P_{\text{loss}} = 1 - \exp(-\kappa H). \tag{35}$$

For a given orbital region and initial fragment physical properties, this probability depends on the initial fragment population $x_0$, the mission lifetime $T_L$, and the satellite cross-sectional area $A_{sc}$. The probability of loss of manoeuvrability provides a measure for sustained risk.

Figure 8a illustrates how the sustained risk to satellite operations varies with the initial fragment population $x_0$ and mission lifetime $T_L$. The probability of loss of manoeuvrability increases with both quantities. From an operational perspective, this representation enables satellite operators to quantify the impact of the debris environment on their assets over the intended mission lifetime. For a given initial fragment population $x_0$ and an acceptable upper limit on $P_{\text{loss}}$, the corresponding probability contour can be used to determine the maximum admissible mission lifetime under the risk constraint.

Figure 8b further illustrates the distinction between local dynamical stability and sustained risk to satellite operations, using a sustained risk limit of 1% as an example. Importantly, the local instability threshold $x_l$ does not align with sustained risk limit, giving rise to two distinct gaps. In Gap I, despite a monotonically decreasing fragment population, the cumulative collision events over the mission lifetime can result in an unacceptable probability of loss of manoeuvrability. Conversely, in Gap II, despite an initially increasing fragment population, the sustained risk remains acceptable over sufficiently short mission lifetimes. These two gaps demonstrate that the instability limit on the growth of the number of objects is neither a sufficient nor a necessary condition for a sustainable operational environment.

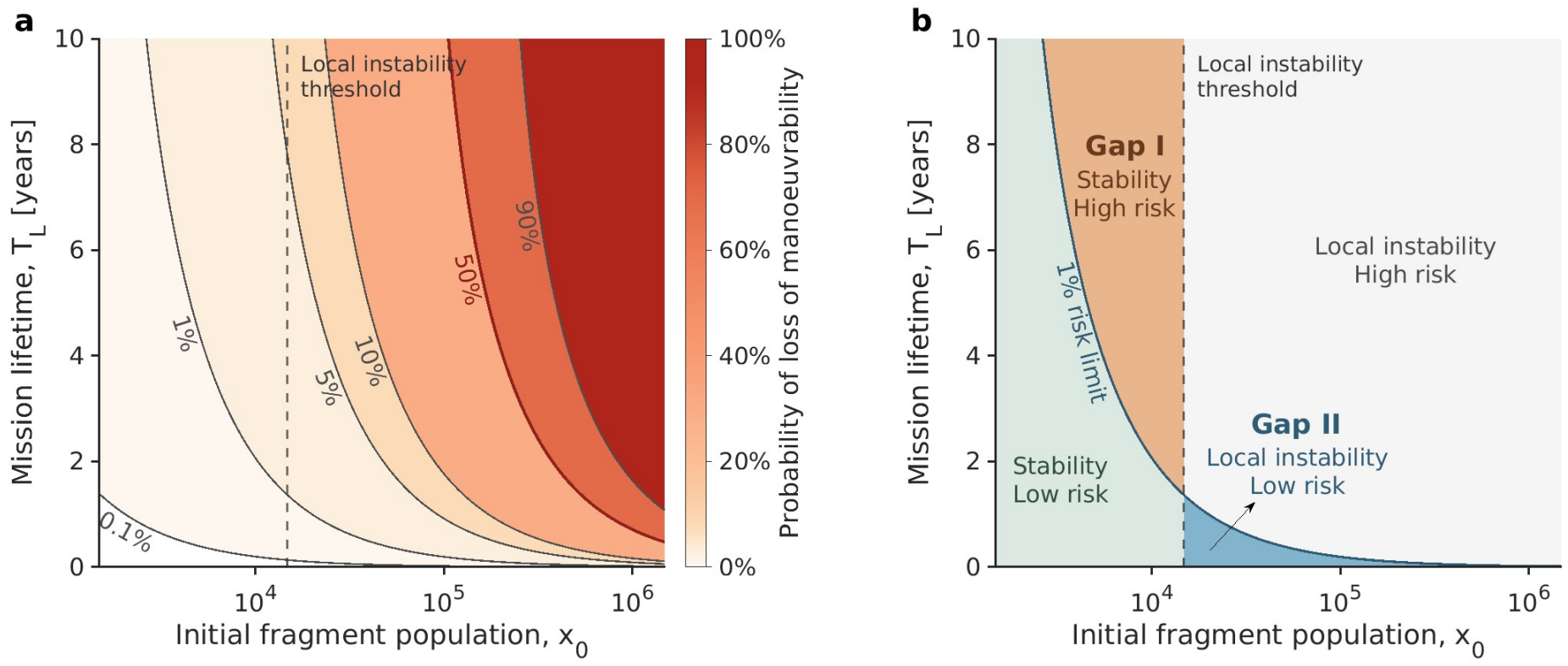

**Fig. 8**: **Dynamical stability versus sustained risk to satellite operations.** a, Probability of loss of manoeuvrability for a satellite with a cross-sectional area of 10 $m^2$ operating in the 500–600 km altitude shell, as a function of the initial fragment population $x_0$ and mission lifetime $T_L$. The contours represent different probability levels, and the vertical dashed line indicates the local instability threshold $x_l$. b, Classification of the orbital environment based on the local stability limit and an illustrative sustained risk limit of 1%.

### 2.2.5 Constant Coefficient Case

Figure 9 illustrates the population evolution with constant average cross-sectional area. As expected, the population converges to zero when the initial population is below a critical value, whereas it grows without bound when the initial population exceeds this value. Interestingly, this critical value coincides with the limit $x_l$ identified in the variable-coefficient formulation. However, the physical interpretation of $x_l$ differs between the two cases. In the constant-coefficient formulation, as commonly adopted in conventional population models, $x_l$ separates initial conditions leading to population decay from those leading to unbounded growth. In the variable-coefficient formulation, by contrast, $x_l$ represents a local instability limit: when $x_0 > x_l$, the population initially increases but may subsequently reach a maximum and decline as the physical properties evolve. When $x_0 < x_l$, the population decreases towards zero.

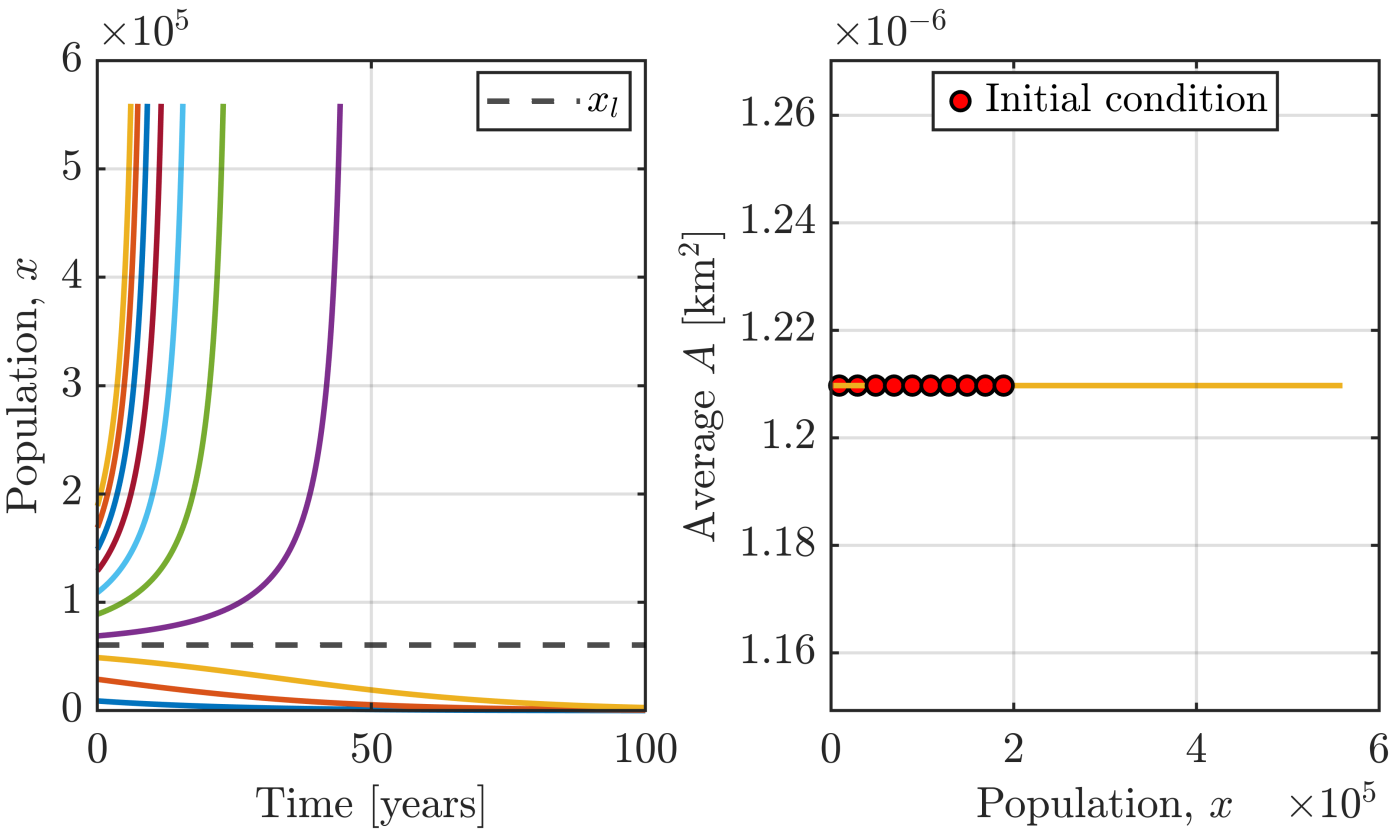

**Fig. 9**: Population evolution and average cross-section area evolution of a one-node system under the assumption $dA = 0$, together with the $x_l$ threshold computed in Equation (17).

In summary, this result has two implications: 1) there is no runaway effect, but 2) there is a local instability (in space and time) around $x = x_l$. For initial populations larger than $x_l$ the environment is temporarily unstable and can grow for a limited period of time.

## 2.3 Carrying Capacity of Individual Orbital Regions

From previous section, one can see that for an isolated orbital region, the separation between different population growth regimes can be characterised by a single critical value. For a network of interacting orbital regions, however, the population dynamics of each region depends on the populations of other regions. Consequently, the critical population of an individual region depends on the surrounding orbital environment. In this section, we investigate how the interactions between orbital regions influence the stability of each region and derive a definition of orbital carrying capacity. Note that although the full dynamical system has no equilibrium due to the evolution of fragment physical properties, the zeros of the equations with constant coefficients remain useful for identifying the boundaries between local population transient growth and decline, which form the basis of our carrying capacity analysis. In the following those solutions are computed for each region by assuming that the population in each other region is frozen at the value of the current environment.

Based on the general form of node dynamics Eq. (86), the dynamics of a fragment node $S_i$ can be reduced to

$$\Delta \hat{x}_{S_i} = \mathbf{A}^{S_i} \hat{\mathbf{X}} \Delta t + \hat{\mathbf{X}}^T \mathbf{Q}^{S_i} \hat{\mathbf{X}} \Delta t \tag{36}$$

where $\mathbf{Q}^{S_i} = \mathbf{B}^{S_i} + \frac{1}{2}\left(\mathbf{C}^{S_i} + \mathbf{C}^{S_i T}\right), \quad \mathbf{Q}^{S_i} \in \mathbb{R}^{4n \times 4n}$.

Given $\hat{\mathbf{X}} = \hat{x}_{S_i}\mathbf{e}_{S_i} + \mathbf{y}$, where $\mathbf{e}_{S_i}$ is the unit vector corresponding to node $S_i$, and $\mathbf{y}$ contains the fixed populations of all other nodes, with $y_{S_i} = 0$.

$$\Delta \hat{x}_{S_i} = \mathbf{A}^{S_i}(\hat{x}_{S_i}\mathbf{e}_{S_i} + \mathbf{y})\Delta t + (\hat{x}_{S_i}\mathbf{e}_{S_i} + \mathbf{y})^T \mathbf{Q}^{S_i}(\hat{x}_{S_i}\mathbf{e}_{S_i} + \mathbf{y})\Delta t \tag{37}$$

where the expansion of the first term in Eq. (37) is

$$\hat{x}_{S_i}\mathbf{A}^{S_i}\mathbf{e}_{S_i} + \mathbf{A}^{S_i}\mathbf{y} \tag{38}$$

and the expansion of the second term in Eq. (37) is

$$\hat{x}_{S_i}^2 \mathbf{e}_{S_i}^T \mathbf{Q}^{S_i}\mathbf{e}_{S_i} + \hat{x}_{S_i}\mathbf{e}_{S_i}^T \mathbf{Q}^{S_i}\mathbf{y} + \hat{x}_{S_i}\mathbf{y}^T \mathbf{Q}^{S_i}\mathbf{e}_{S_i} + \mathbf{y}^T \mathbf{Q}^{S_i}\mathbf{y} \tag{39}$$

Since $\mathbf{Q}^{S_i}$ is symmetric, Eq. (36) can be rewritten as

$$\Delta \hat{x}_{S_i} = L_a \hat{x}_{S_i}\Delta t + L_b \hat{x}_{S_i}^2 \Delta t + L_c \Delta t \tag{40}$$

where

$$\begin{aligned} L_a &= \mathbf{A}^{S_i}\mathbf{e}_{S_i} + 2\mathbf{e}_{S_i}^T \mathbf{Q}^{S_i}\mathbf{y} \\ L_b &= \mathbf{e}_{S_i}^T \mathbf{Q}^{S_i}\mathbf{e}_{S_i} \\ L_c &= \mathbf{A}^{S_i}\mathbf{y} + \mathbf{y}^T \mathbf{Q}^{S_i}\mathbf{y} \end{aligned} \tag{41}$$

Under the assumption of constant coefficients and constant number of objects in other nodes affecting node $S_i$. Of course node $S_i$ affects the dynamics of other nodes hence the limit solutions we develop in this section have to be understood as the population values at which the growth $\Delta \hat{x}_{S_i}$ changes sign at a given time step. These population values can be found by setting $\Delta \hat{x}_{S_i} = 0$, which gives

$$x_{S_i,l}^- = \frac{-L_a - \sqrt{L_a^2 - 4L_b L_c}}{2L_b}, \qquad x_{S_i,l}^+ = \frac{-L_a + \sqrt{L_a^2 - 4L_b L_c}}{2L_b} \tag{42}$$

The growth rate in a neighbourhood of these two solutions can be determined by differentiating Eq. (37) with respect to $x$ gives

$$f'(x) = 2L_b x + L_a. \tag{43}$$

substituting the two equilibrium solutions from Eq. (42), we obtain $f'(x_{S_i,l}^-) < 0$, and $f'(x_{S_i,l}^+) > 0$. If $\mathbf{y} = \mathbf{0}$, Eq. (42) can be reduced to the limit of a single node network as shown in Eq. (17). Given that $L_b > 0$ and $L_c > 0$, Vieta's formulas yield

$$x_{S_i,l}^- x_{S_i,l}^+ = \frac{L_c}{L_b} \geq 0 \tag{44}$$

therefore, the two real solutions must have the same sign. Based on the existence and signs of the solutions, three distinct cases can be identified:

- **Case 1: Two positive real values ($x^-_{S_i,l} > 0$ and $x^+_{S_i,l} > 0$).** As suggested in paper [4], $x^-_{S_i,l}$ corresponds to the unstable threshold, and $x^+_{S_i,l}$ corresponds to the runaway threshold. With the assumption of constant coefficients, if the initial population $x_0 < x^-_{S_i,l}$, the population increases and eventually stabilizes at $x^-_{S_i,l}$. If $x^-_{S_i,l} < x_0 < x^+_{S_i,l}$, the population decreases and converges to $x^-_{S_i,l}$. If $x_0 > x^+_{S_i,l}$, the population grows without bound.

  However, accounting for the evolution of physical properties leads to qualitatively different population dynamics. Regardless of the initial population, the population eventually converges to zero. Specifically, if $x_0 < x^-_{S_i,l}$, the population initially increases before reaching a maximum and subsequently declining towards zero. If $x^-_{S_i,l} < x_0 < x^+_{S_i,l}$, the population decreases monotonically towards zero. If $x_0 > x^+_{S_i,l}$, the population initially increases but eventually reaches a maximum and decreases towards zero.

- **Case 2: Two negative real values ($x^-_{S_i,l} < 0$ and $x^+_{S_i,l} < 0$).** The population of node $S_i$ increases regardless of its initial population, reaches a maximum, and subsequently decreases towards zero. This case occurs when

  $$\begin{cases} L_a > \sqrt{L_a^2 - 4L_bL_c} \\ L_a^2 \geq 4L_bL_c \end{cases} \quad \Longleftrightarrow \quad L_a \geq 2\sqrt{L_bL_c} \tag{45}$$

  primarily due to the contribution of the second term in $L_a$. Specifically, $2\mathbf{e}_{S_i}^T\mathbf{Q}^{S_i}\mathbf{y}$ accounts for the net contribution of cross-collisions between objects in node $S_i$ and those in other nodes within the same orbital shell. When the fragment production resulting from these collisions exceeds the corresponding removal rate, this term can become sufficiently positive to make both equilibrium solutions negative. Note that if this term is neglected, $L_a$ reduces to $\mathbf{A}^{S_i}\mathbf{e}_{S_i}$, which is always negative, consequently, Case 2 cannot occur without accounting the cross-collisions between node $S_i$ and other nodes within the same orbital shell.

- **Case 3: No real values.** This case occurs when th discriminant $L_a^2 - 4L_bL_c < 0$. Since $L_b > 0$, the population variation $\Delta\hat{x}_{S_i}$ remains positive for any non-negative population. Consequently, the population in node $S_i$ initially increases regardless of its initial value, reaches a maximum, and subsequently decreases towards zero.

Although Cases 2 and 3 show the same qualitative population evolution trend, their underlying mechanisms differ. Unlike Case 2, where cross-collisions generate a sufficiently large positive contribution to overcome natural decay, Case 3 can occur even when the coefficient $L_a$ remains negative. In this case, the combined contributions of self-collisions and fragment inflow from other nodes dominates the inflow to node $S_i$.

Figure 10 illustrates the spatial distribution of positive real solution across orbital altitude and inclination. Interestingly, none of the nodes with two positive real solutions has a current population exceeding its unstable solution. However, many nodes have no positive real solution, suggesting the a runaway effect in these regions under the constant-coefficient assumption, whereas the same regions exhibit local instability under the variable-coefficient model. Figure 11 further shows classification of orbital regions based on the existence of solutions and the population relative to these solutions. Most nodes with two positive real solutions have populations below their stable solutions, while some nodes at lower altitudes and inclinations have populations between the stable and unstable solution. No nodes are found above their unstable solutions. Consistently, Figure 12 shows that the regions with populations below the stable solution generally exhibit positive population growth, whereas those between the two positive real solutions exhibit negative population growth.

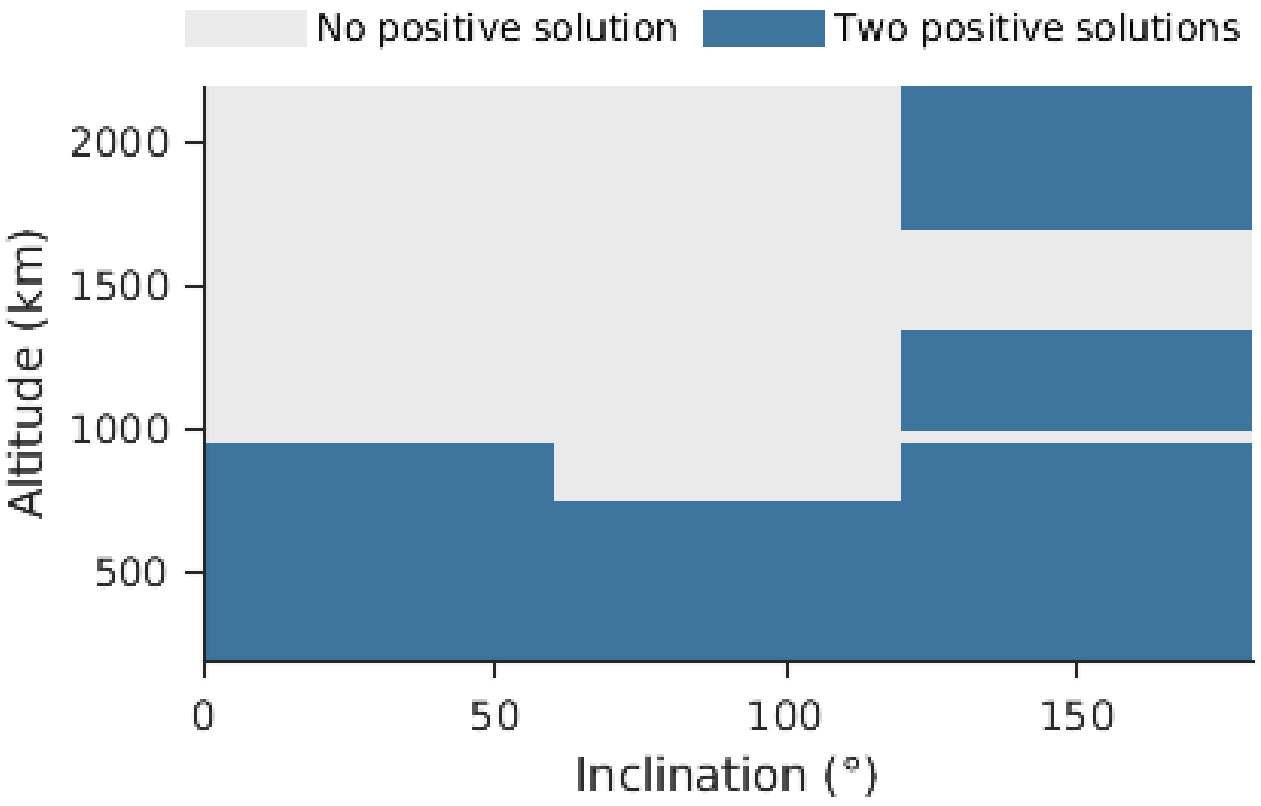

**Fig. 10**: Spatial distribution of positive real solutions across orbital altitude and inclination. Blue regions indicate orbital nodes with two distinct positive real solutions, whereas grey regions indicate nodes with no positive real solutions under the constant-coefficient model.

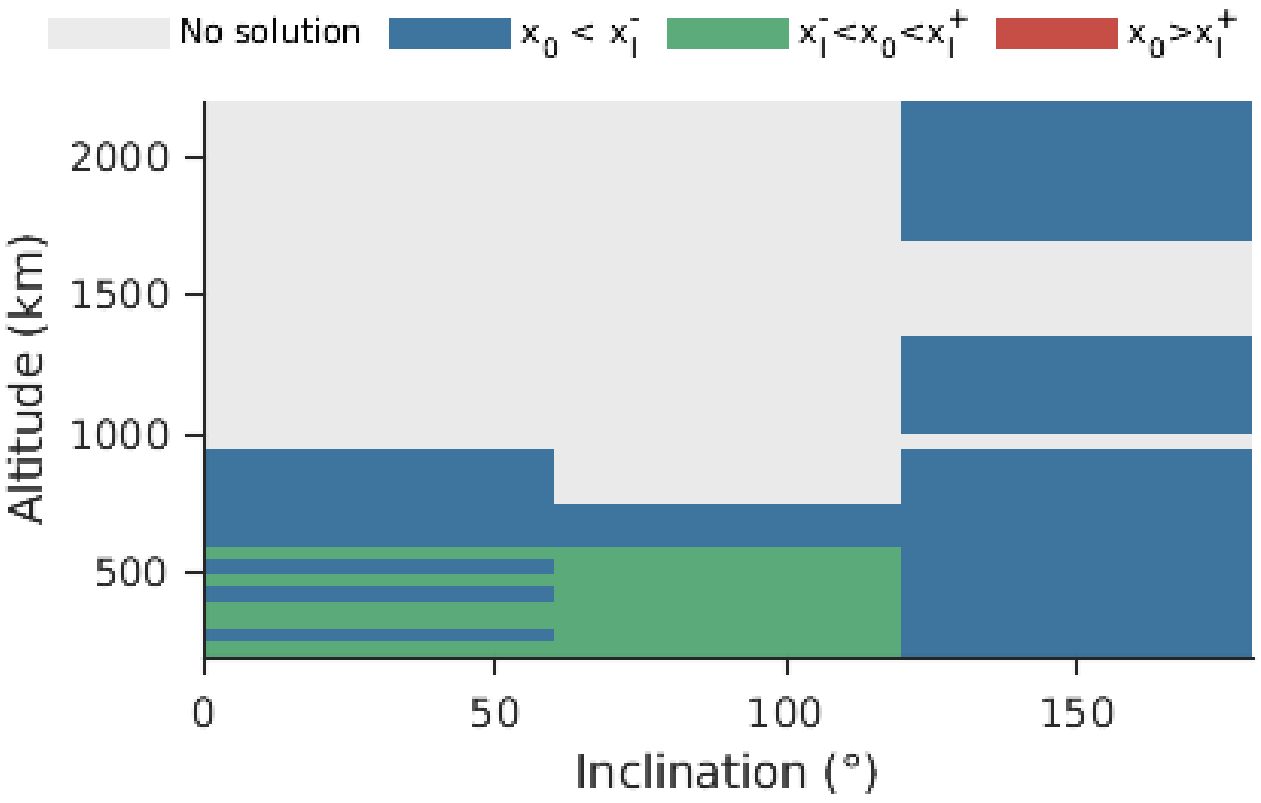

**Fig. 11**: Spatial distribution of initial populations relative to the solutions.

Figure 13 presents the collision rates across altitude shells and the corresponding population distribution in 2023. In particular, the absence of positive real solution around 1500 km coincides with a relatively high orbital population and a secondary peak in the collision rate.

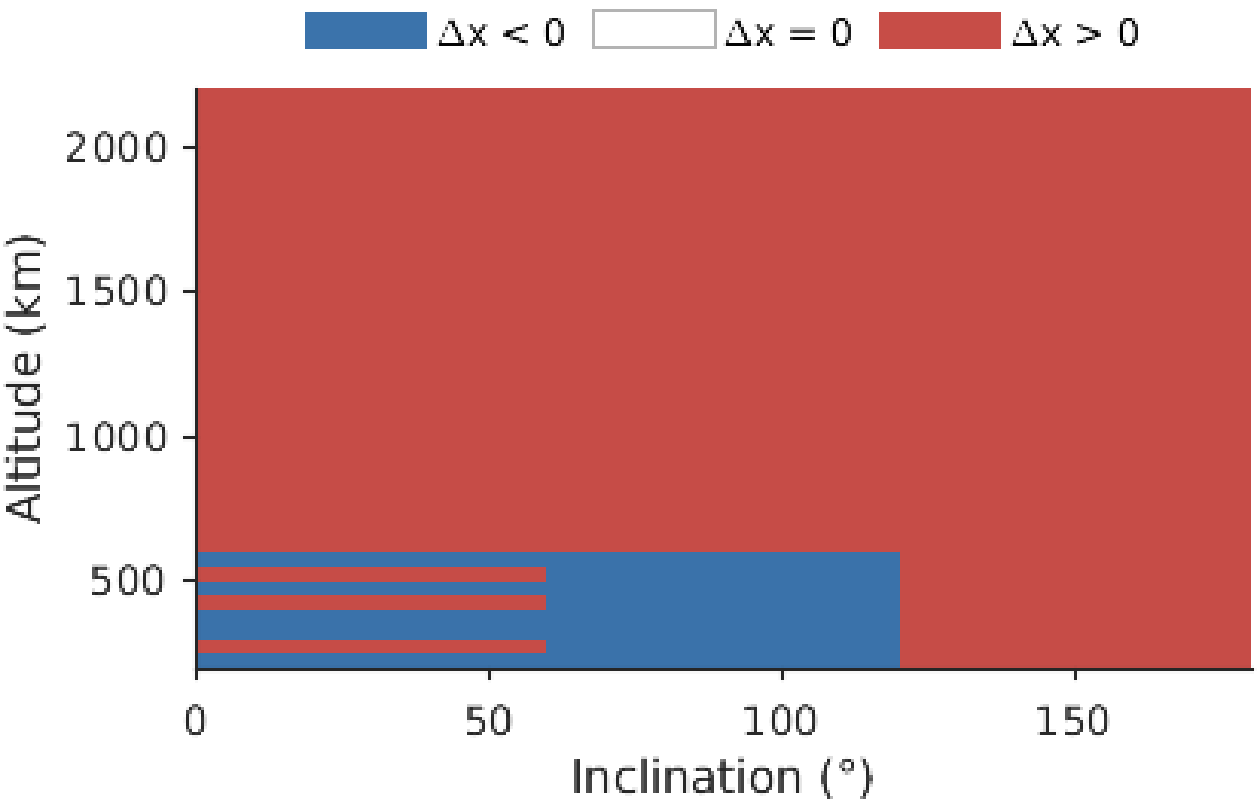

**Fig. 12**: Spatial distribution of population variation across orbital regions. Sign of the instantaneous population variation in each orbital region, where blue, white and red indicate negative, zero and positive population variation, respectively.

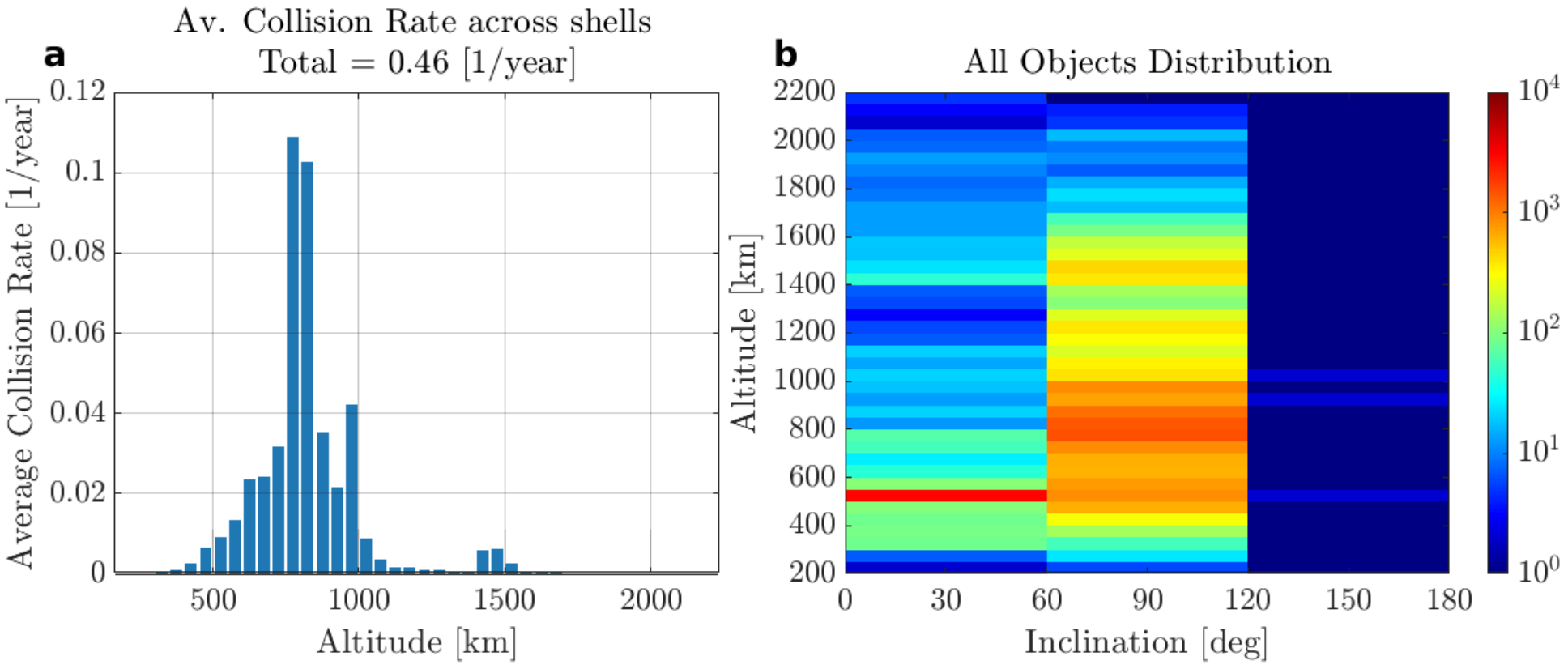

**Fig. 13**: Spatial distribution of collision rates and orbital populations in year 2023. a. Average collision rate across altitude shells, with a total collision rate of 0.46 events per year. b. Distribution of the total number of objects across altitude–inclination regions.

Taking the 2023 initial population as an example, consider the fragment node in altitude shell between 650 and 700 km, and inclination bin between 60 and 120 degree, Figure 14 shows population evolution under different initial populations $x_0$ relative to the solutions.

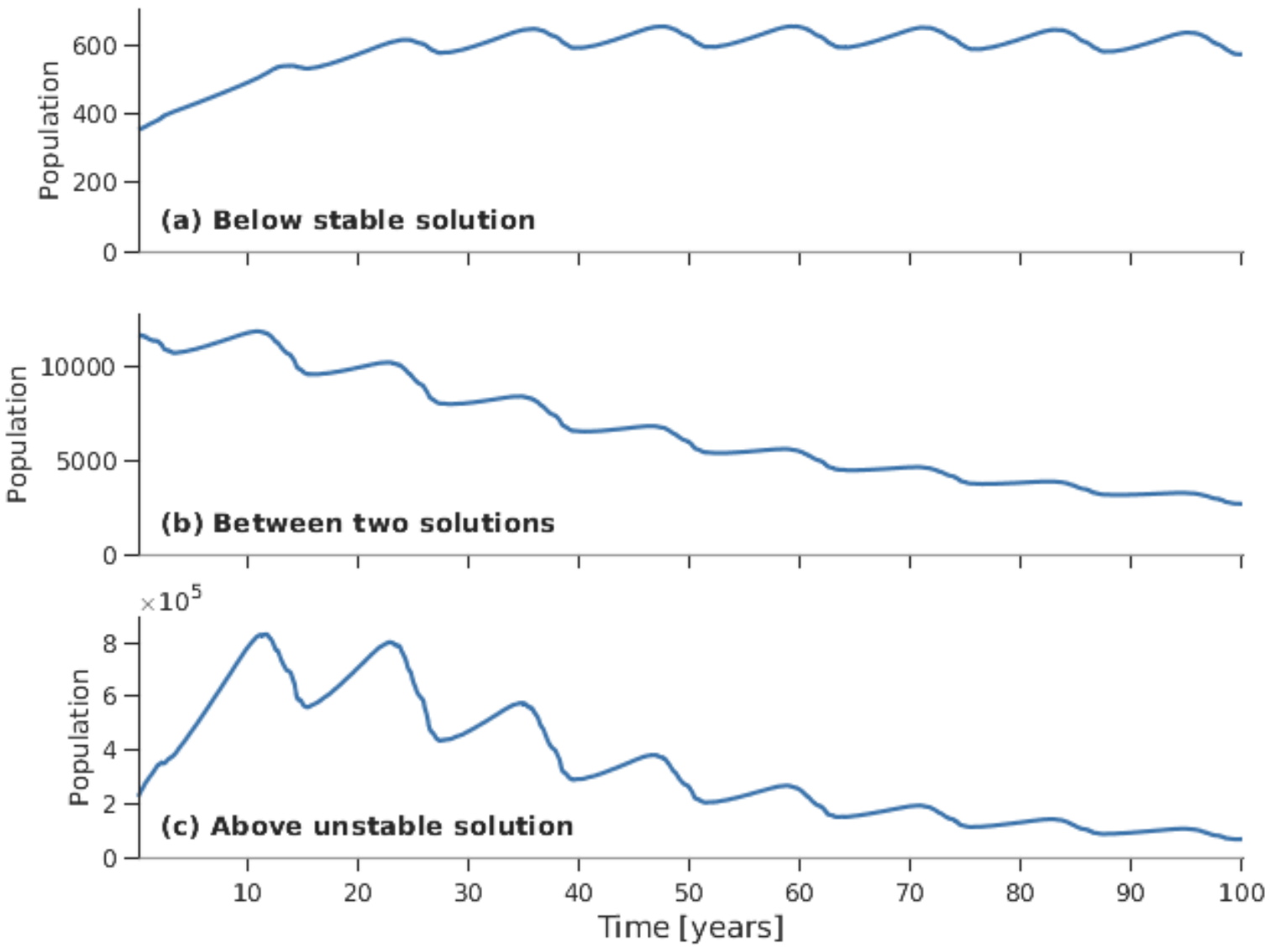

**Fig. 14**: Population evolution under different initial conditions relative to the two solutions, where stable solution $x^-_{S_i,l} = 710$ and unstable solution $x^+_{S_i,l} = 22641$. (a) Initial population below the stable solution. (b) Initial population between the stable and unstable solutions. (c) Initial population above the unstable solution.

**Definition 1** (Dynamical Orbital Carrying Capacity) Given an environment and assuming that all the objects are non-manoeuvrable and are not disposed of within the simulation time, the dynamical orbital carrying capacity of a given region, or node of the network, is defined as the bifurcation limit $x^+_{S_i,l} \geq 0$. If this limit is negative or a complex number the region is already above capacity.

It is important to underline that this definition only relies on the growth rate of the number of objects in a given region of space starting from an existing environment.

## 2.4 Implications for Space Debris Mitigation and Remediation

The previous analysis demonstrates that orbital carrying capacity depend not only on the population within an orbital region but also on its interactions with other regions. This observation provides a basis for investigating how interventions such as mitigation and remediation measures may influence the orbital carrying capacity.

Specifically, Figure 11 shows that several orbital regions have no real solution, indicating that their fragment populations initially increase regardless of their initial values, under the current space environment. In this section, we investigate whether mitigation measures, such as Collision Avoidance Manoeuvres (CAM), and remediation measures, such as Active Debris Removal (ADR), can alter the solution discriminate of these regions and enable the existence of positive real solutions.

From a theoretical perspective, the existence of positive real solution in orbital region $i$ is determined by the sign of the discriminant

$$\Delta_i = (L_a^2 - 4L_bL_c)_i \tag{46}$$

A non-negative discriminant indicates the existence of real solutions. In the following subsections, we study how CAM and ADR influence $\Delta_i$ and whether they can restore real solutions in regions where none initially exist.

### 2.4.1 Impact of Collision Avoidance Manoeuvres

Consider CAM success rate $s_{CAM}$, and its contribution is included in the collision coefficients matrix $\mathbf{Q}^{S_i}$, which can be decomposed into a CAM modulation matrix $\boldsymbol{\alpha}$ and a CAM-independent coefficient matrix $\mathbf{Q}_0^{S_i}$ through the Hadamard product:

$$\mathbf{Q}^{S_i} = \alpha \odot \mathbf{Q}_0^{S_i} \tag{47}$$

where the entries of $\boldsymbol{\alpha}$ represent the CAM factors associated with different pairs of object populations

$$\alpha_{S_iS_j} = \begin{cases} (1 - s_{CAM})^2 & \text{if both } S_i \text{ and } S_j \text{ are } P, \\ (1 - s_{CAM}) & \text{if either } S_i \text{ or } S_j \text{ is } P, \\ 1 & \text{else} \end{cases} \tag{48}$$

Substituting Eq. (47) into the expression of $\Delta_i$ in Eq. (46)

$$\Delta_i = \left[\mathbf{A}^{S_i}\mathbf{e}_{S_i} + 2\mathbf{e}_{S_i}^T \left(\alpha \odot \mathbf{Q}_0^{S_i}\right) \mathbf{y}\right]^2 - 4 \left[\mathbf{e}_{S_i}^T \left(\alpha \odot \mathbf{Q}_0^{S_i}\right) \mathbf{e}_{S_i}\right] \left[\mathbf{A}^{S_i}\mathbf{y} + \mathbf{y}^T \left(\alpha \odot \mathbf{Q}_0^{S_i}\right)^{S_i} \mathbf{y}\right] \tag{49}$$

Figure 15 shows the fractions of orbital regions in different categories as a function of the CAM success rate. Although increasing the CAM success rate changes the classification of some orbital regions, its overall impact remains limited. In particular, the fraction of regions without real solutions decreases only slightly, from approximately 75% to 74%, with little further change as the CAM success rate increases to 100%. This suggests that, under the current state of the orbital environment, CAM alone is insufficient to substantially reduce the number of orbital regions without real solutions.

### 2.4.2 Impact of Active Debris Removal

Consider ADR rate $\phi_{S_i}$ for node $S_i$, the enhanced decay term is

$$\mathbf{A}^{S_i} + \phi_{S_i}\mathbf{e}_{S_i}^T \tag{50}$$

substituting Eq. (50) into the expression of $\Delta_i$ in Eq. (46)

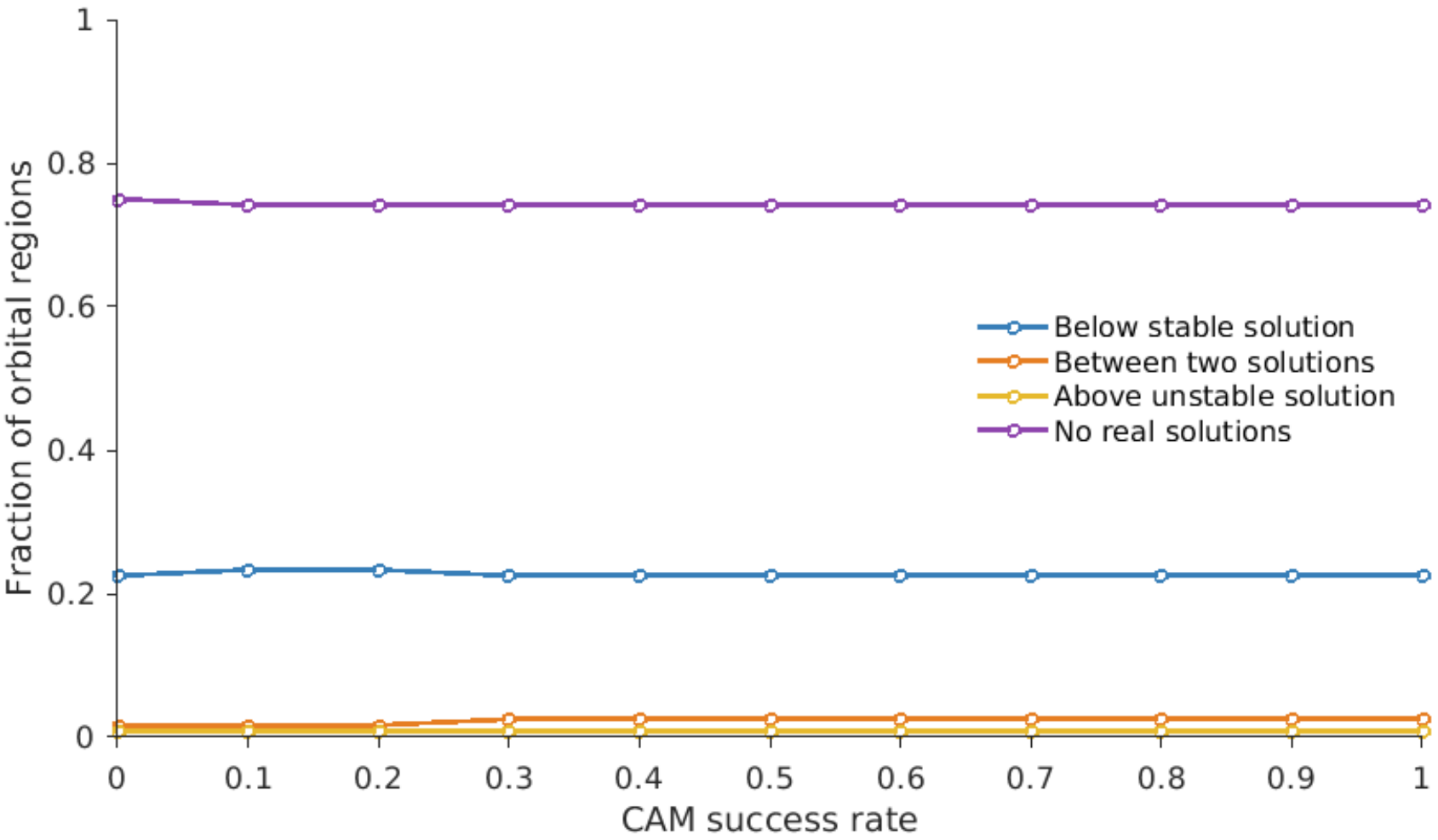

**Fig. 15**: Effect of CAM success rate on the classification of orbital regions based on their critical population solutions.

$$\Delta_i = \left[(\mathbf{A}^{S_i} + \phi_{S_i}\mathbf{e}_{S_i}^T)\mathbf{e}_{S_i} + 2\mathbf{e}_{S_i}^T\mathbf{Q}^{S_i}\mathbf{y}\right]^2 - 4\left(\mathbf{e}_{S_i}^T\mathbf{Q}^{S_i}\mathbf{e}_{S_i}\right)\left[(\mathbf{A}^{S_i} + \phi_{S_i}\mathbf{e}_{S_i}^T)\mathbf{y} + \mathbf{y}^T\mathbf{Q}^{S_i}\mathbf{y}\right] \tag{51}$$

Rearranging yields

$$\Delta_i(\phi_{S_i}) = \phi_{S_i}^2 + l_i\phi_{S_i} + \Delta_i(0) \tag{52}$$

where

$$l_i = 2\mathbf{A}^{S_i}\mathbf{e}_{S_i} + 4\mathbf{e}_{S_i}^T\mathbf{Q}^{S_i}\mathbf{y} - 4(\mathbf{e}_{S_i}^T\mathbf{Q}^{S_i}\mathbf{e}_{S_i})(\mathbf{e}_{S_i}^T\mathbf{y}) \tag{53}$$

setting $\Delta_i(\phi_{S_i}) = 0$, two real solutions always exist for $\Delta_i(0) < 0$, and the only negative critical value is

$$\phi_{S_i}^{\text{crit}} = \frac{-l_i - \sqrt{l_i^2 - 4\Delta_i(0)}}{2}. \tag{54}$$

therefore

$$\begin{cases} \Delta_i(\phi_{S_i}) < 0, & \phi_{S_i}^{\text{crit}} < \phi_{S_i} < 0, \\ \Delta_i(\phi_{S_i}) \geq 0, & \phi_{S_i} \leq \phi_{S_i}^{\text{crit}}. \end{cases} \tag{55}$$

Figure 16 illustrates the impact of ADR rate on the existence of equilibria across orbital regions. As the ADR rate increases, the fraction of regions without real equilibria decreases from approximately 75% to zero. In particular, all regions have real solutions when the ADR rate is above approximately 0.03 $\text{yr}^{-1}$, demonstrating the potential of ADR to reduce the number of orbital regions without real solutions.

For a given ADR rate, another important question is which nodes should be prioritised for removal to most effectively increase the discriminants across the orbital network. To address this, we compute the partial derivative of the discriminant $\Delta_i$ of fragment node $F_i$ with respect to the population $y_{S_j}$ of node $S_j$. The corresponding Jacobian matrix is derived as follows:

$$J_{S_j}^{\Delta_i} = \frac{\partial \Delta_i}{\partial \hat{y}_{S_j}} = 2L_a \frac{\partial L_a}{\partial \hat{y}_{S_j}} - 4L_c \frac{\partial L_b}{\partial \hat{y}_{S_j}} - 4L_b \frac{\partial L_c}{\partial \hat{y}_{S_j}}, \qquad \mathbf{J}^{\Delta} \in \mathbb{R}^{n \times 4n} \tag{56}$$

where

$$\begin{aligned}
\frac{\partial L_a}{\partial y_{S_j}} &= 2\mathbf{e}_{S_i}^T \mathbf{Q}^{S_i} \mathbf{e}_{S_j} \\
\frac{\partial L_b}{\partial y_{S_j}} &= 0 \\
\frac{\partial L_c}{\partial y_{S_j}} &= \mathbf{A}^{S_i} \mathbf{e}_{S_j} + 2\mathbf{e}_{S_j}^T \mathbf{Q}^{S_i} \mathbf{y}
\end{aligned} \tag{57}$$

hence we have

$$\frac{\partial \Delta_i}{\partial y_{S_i}} = 4L_a \mathbf{e}_{S_i}^T \mathbf{Q}^{S_i} \mathbf{e}_{S_j} - 4L_b \left( \mathbf{A}^{S_i} \mathbf{e}_{S_j} + 2\mathbf{e}_{S_j}^T \mathbf{Q}^{S_i} \mathbf{y} \right) \tag{58}$$

a more compact form

$$\frac{\partial \Delta_i}{\partial \mathbf{y}} = 4L_a \mathbf{e}_{S_i}^T \mathbf{Q}^{S_i} - 4L_b \left( \mathbf{A}^{S_i} + 2\mathbf{y}^T \mathbf{Q}^{S_i} \right) \tag{59}$$

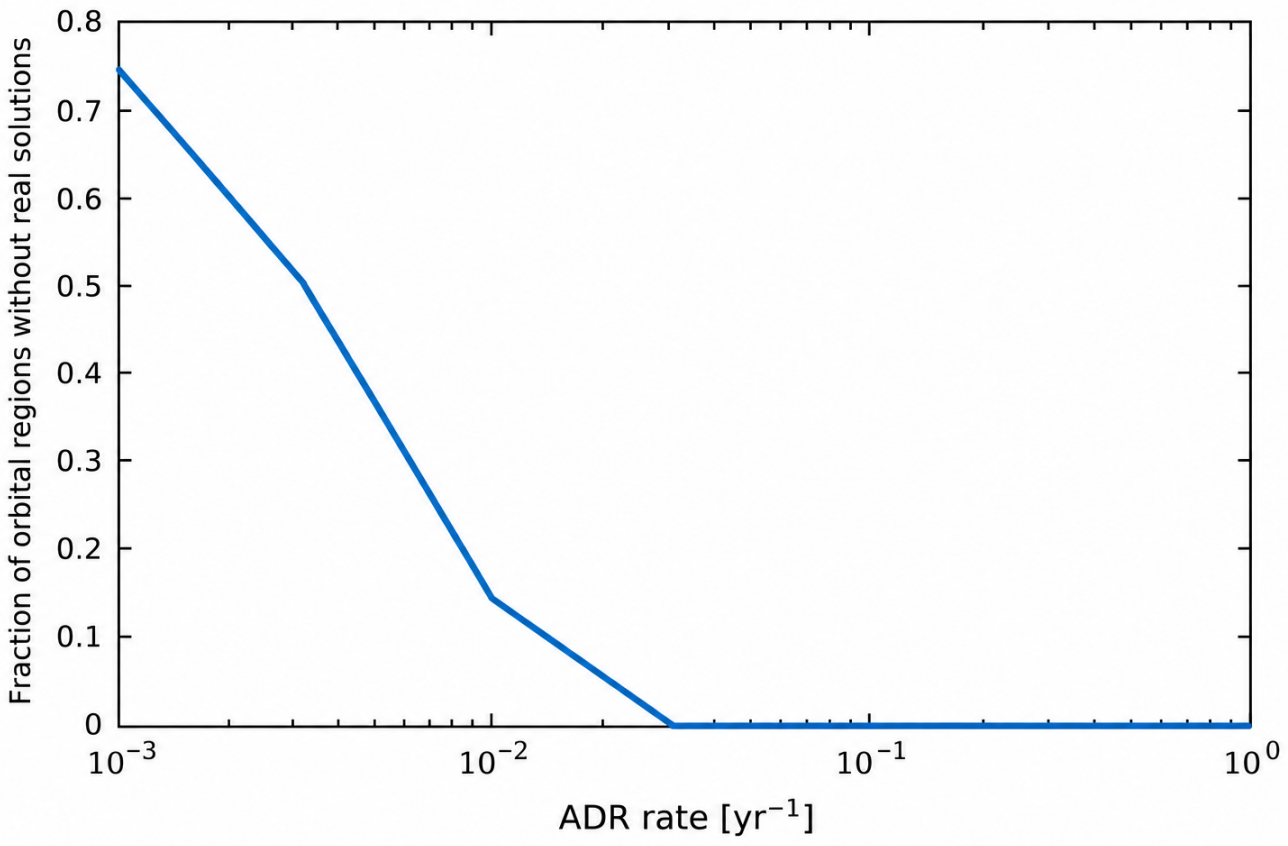

**Fig. 16**: Effect of active debris removal rate $\phi$ on the fraction of orbital regions without real solution.

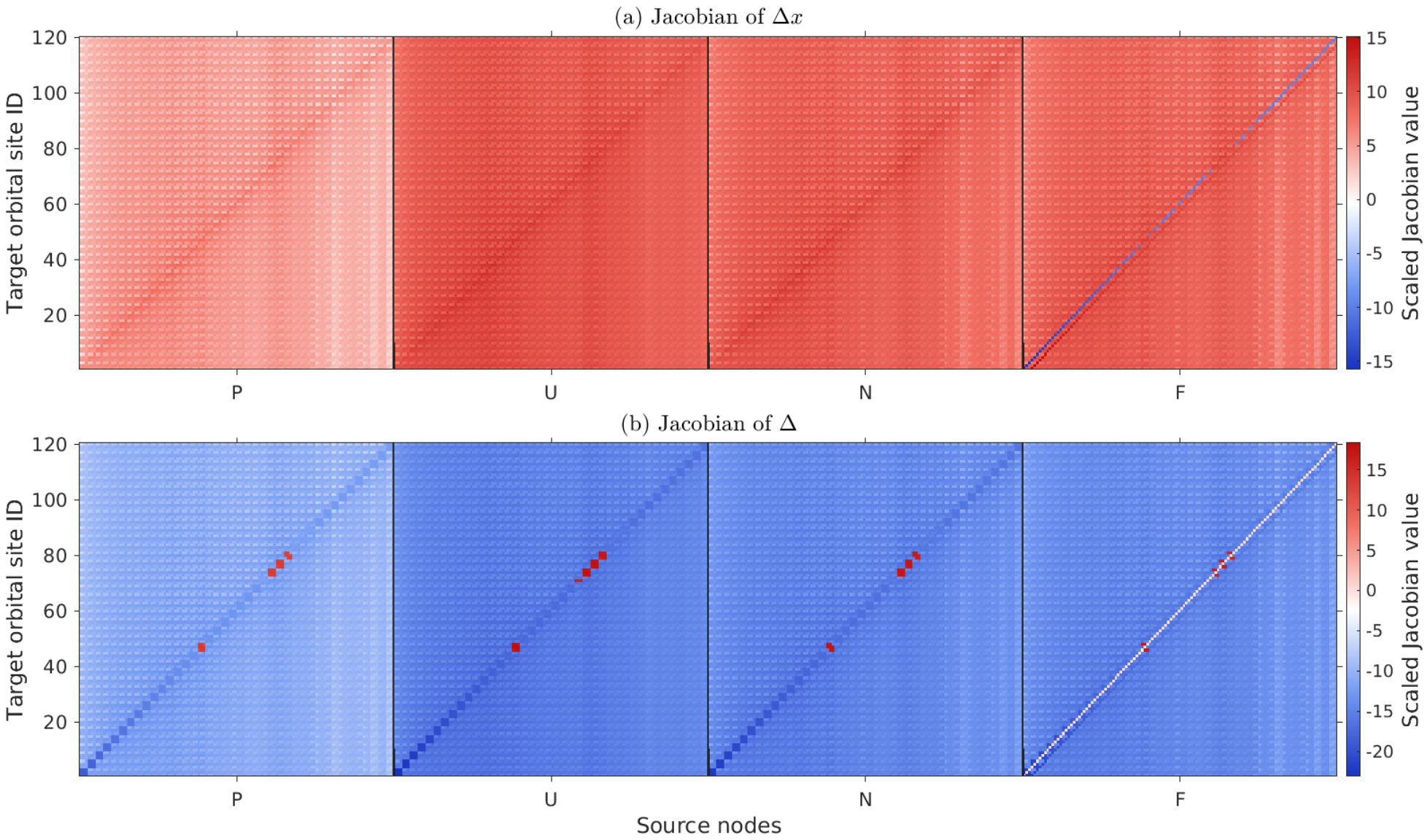

**Fig. 17**: Sensitivity of fragment population dynamics and equilibrium conditions

We can also derive the Jacobian matrix for variation in population with respect to each node

$$J_{S_j}^{\dot{x}_i} = \frac{\partial(\mathbf{A}^{S_i}\hat{\mathbf{X}} + \hat{\mathbf{X}}^T\mathbf{Q}^{S_i}\hat{\mathbf{X}})}{\partial x_{S_i}} = \mathbf{A}^{S_i} + 2\hat{\mathbf{X}}^T\mathbf{Q}^{S_i}, \qquad \mathbf{J}^{\dot{\mathbf{X}}} \in \mathbb{R}^{n \times 4n} \tag{60}$$

To visualise Jacobian entries spanning several orders of magnitude while preserving their signs, a signed logarithmic transformation is applied to each entry of the Jacobian matrix as $J_{ij}^{\text{scaled}} = \text{sign}(J_{ij}) \log_{10}\left(1 + \frac{|J_{ij}|}{J_{\text{ref}}}\right)$ where $J_{\text{ref}}$ is the minimum non-zero absolute value among all finite entries of the Jacobian matrix $J_{\text{ref}} = \min_{\substack{J_{ij} \neq 0 \\ |J_{ij}| < \infty}} |J_{ij}|$. This transformation compresses the wide range of Jacobian values while preserving their signs and zero entries, allowing both weak and strong sensitivities to be visualised on the same colour scale. Figure 17 presents the Jacobian matrices of fragment population change and solution discriminate $\Delta_i$ with respect to the population variation in different nodes. The results show predominantly positive sensitivities for fragment population change and negative sensitivities for $\Delta_i$, indicating that reductions in node populations generally tend to suppress fragment growth while shifting the $\Delta_i$ towards higher values. The heterogeneous sensitivity patterns also highlight the varying influence of source nodes across orbital regions, providing the basis for identifying and prioritising potential intervention targets.

Since we are interested in increasing the discriminants of fragment nodes that currently have no real solutions, we define the set

$$\mathcal{I} = \{i \mid \Delta_i < 0\}. \tag{61}$$

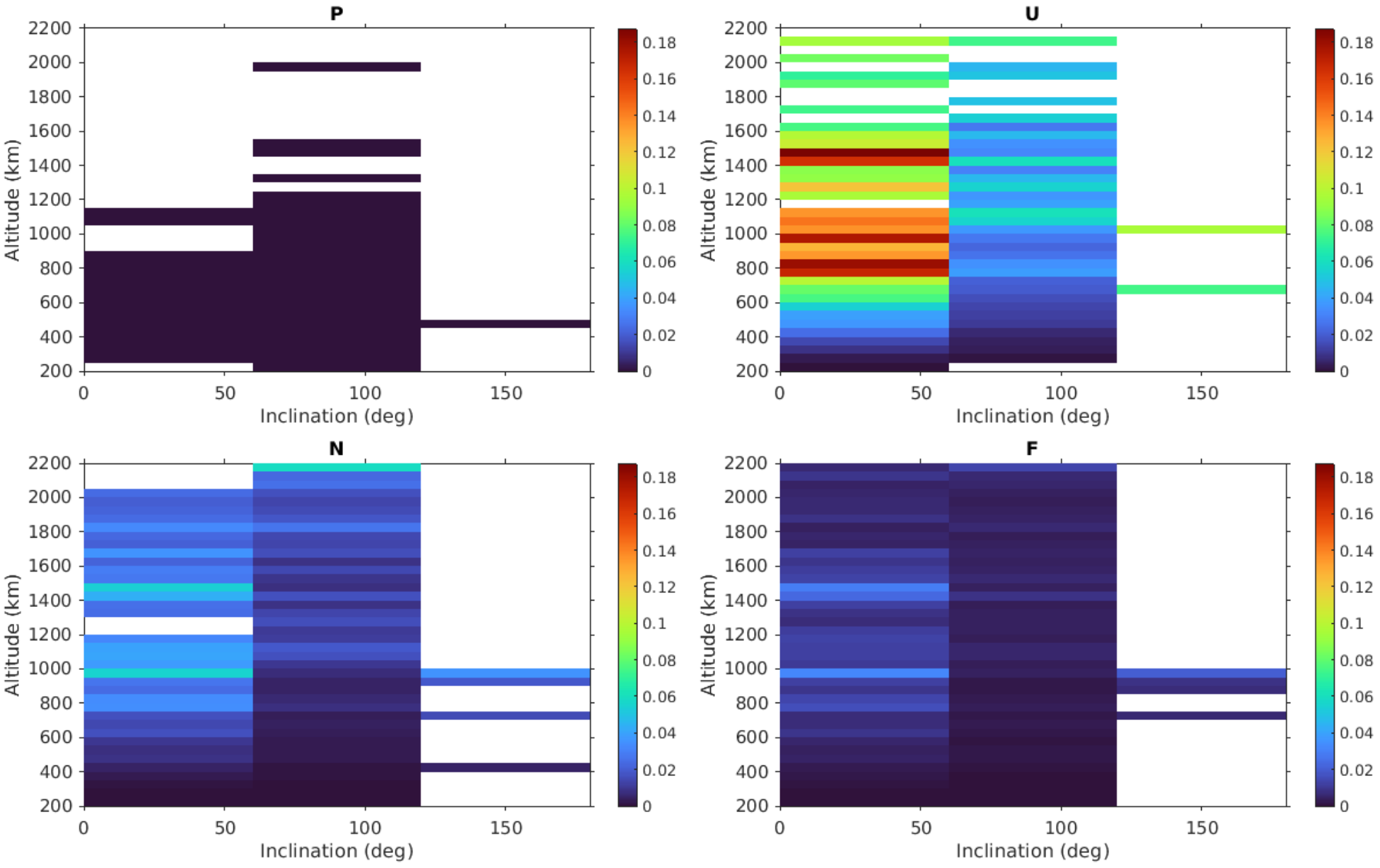

**Fig. 18**: Spatial distribution of criticality score $R_{S_i}$

For a given node $S_j$, we consider the derivatives of $\Delta_i$ with respect to the population $y_{S_j}$ for all fragment nodes in set $\mathcal{I}$. A negative derivative indicates that a reduction in $y_{S_j}$ increases $\Delta_i$. To quantify the combined effect of reducing the population of node $S_j$ on these discriminants, we define a criticality score $R_{S_j}$ by adding up all the derivative of $\Delta_i$ with respect to the same $y_{S_j}$

$$R_{S_j} = \sum_{\substack{i \in \mathcal{I} \\ S_j \neq F_i}} \frac{\max\left(0, -J_{S_j}^{\Delta_i}\right)}{-\Delta_i}. \tag{62}$$

The summation is restricted to fragment nodes with negative discriminants, and contributions for which the source and target correspond to the same fragment node are excluded. Only negative sensitivities are retained, as these correspond to an increase in the discriminant following a reduction in the source population. A larger $R_j$ indicates a greater aggregated first-order sensitivity towards increasing the discriminants of fragment nodes that currently have no real solution.

The criticality score $R_{S_j}$ quantifies the potential contribution of reducing the population of node $S_j$ to increase the discriminants of fragment nodes with $\Delta_i < 0$. A higher score indicates that removing objects from the corresponding node is expected to produce a greater increase in the discriminants of fragment nodes with $\Delta_i < 0$. Figure 18 shows the spatial distribution of criticality scores across the four object classes. Upper stages exhibit the highest criticality scores, particularly at altitudes between approximately 800 and 1,500 km and inclinations below 60°. Non-manoeuvrable objects show a more widespread but generally weaker contribution, while operational payloads and fragments exhibit relatively low scores.

# 3 Discussion

The results of this study highlights an important distinction between the initial growth of the debris population and its long-term evolution. In conventional population-based models with fixed physical properties, the balance between atmospheric removal rate and collision-driven fragment production rate defines a critical population above which leading to a runaway effect of debris population, known as Kessler Syndrome. Our results show that this interpretation changes when the evolution of physical properties of the debris population are considered. Not only are collisions generating new fragments but are also changing the physical properties of the debris population that determines subsequent collision and removal rates by atmospheric drag. As a consequence, an initially growing fragment population does not necessarily imply a runaway effect, instead, we showed that an initial increase is followed by a decline to zero after reaching a maximum.

The physical mechanism underneath this behaviour was already recognised by Talent [3], who noted that collision-driven reductions in object size could eventually suppress runaway population growth. While previous numerical investigations demonstrated this behaviour under scenarios with continued launch activity, the present study focuses on the intrinsic dynamics of the debris environment in the absence of future launches. For a single node model we, analytically, that the there is a limit value beyond which the population grows to a maximum before converging to zero. Below that value the population steadily converges to zero. This bifurcation point in the initial population corresponds to the equilibrium solution of the dynamics with constant coefficients.

The absence of runaway growth does not imply that the orbital environment can safely accommodate an arbitrarily large population. Populations initially above the threshold $x_l$ can undergo substantial growth before atmospheric removal becomes dominant. While $x_l$ indicates whether the fragment population initially increases, $x_{\max}$ characterises the severity of the subsequent debris accumulation, and $t_{\max}$ identifies when the population reaches its peak. The semi-analytical expressions derived in this study allow these quantities to be rapidly estimated without long-term numerical propagation. Together with the characteristic timescale of population decay, they provide complementary information on the growth of the debris population. Figure 8a and b, however, show that the definition of a threshold on the growth of the debris population does not guarantee a safe and operationally sustainable environment.

The extension from an isolated orbital region to a network of interacting regions demonstrated that the state of the surrounding orbital environment determines not only the critical populations of an individual region but also whether such critical populations exist. Consequently, an orbital region may transition between different population growth regimes even if its own population remains unchanged. On this basis, assuming that all objects are non-manoeuvrable and that no disposal takes place over the simulation period, we define the dynamical orbital carrying capacity of a given orbital region as its non-negative bifurcation limit $x^{+}_{S_i,l}$. If this limit is negative or complex, the region is considered to be already beyond its dynamical carrying capacity. Importantly, this definition relies solely on the population growth rate within a given orbital region and does not necessarily imply sustained runaway growth when the capacity is exceeded. Indeed, consistent with the single-node analysis, populations initially above the unstable solution can experience substantial growth before subsequently declining.

The network formulation also provides a different perspective on the prioritisation of debris removal targets. The benefit of removing an object is not necessarily confined to the orbital region in which it resides, but may extend to other regions through interactions within the network. Consequently, prioritising removal targets solely on the basis of local population or collision risk may overlook their broader influence on the orbital environment. The proposed criticality score provides a means of accounting for such interactions and could support the allocation of limited debris removal resources by identifying populations whose removal could improve the conditions for the existence of real solutions across the network.

# 4 Conclusions

In this paper, we derived a system of equations modelling the mean expected evolution of different orbital region based on a stochastic network representation of the space environment. We showed that conventional source–sink approaches, which assume a constant averaged cross-sectional area of the space objects of different species, lead to qualitatively different long-term evolution compared to full stochastic models. In particular, such assumptions result in an exponential growth of the debris population, whereas NESSY predicts a saturation behaviour due to the decrease in the average cross-sectional area as fragments become progressively smaller after collisions. Modelling assumptions like the evolution of the averaged cross-section area of space objects, can significantly change the quantification of the orbital carrying capacity.

We demonstrated that if the cross-section area is variable with the number of objects and time, the averaged dynamic equation, for a single node representing the environment, presents only one equilibrium solution, the origin. For an initial number of objects below a limit value $x_l$ the population steadily converges to 0. For an initial number of objects beyond $x_l$ the population grows for a limited period of time and then asymptotically converges towards 0. Hence, while there is a local instability, there is no runaway effect or critical number of objects that leads to an exponential increase.

Finally, we investigated how mitigation and remediation measures can alter orbital carrying capacity. Improving collision avoidance alone has a limited impact on the fraction of orbital regions without real solutions, whereas active debris removal can substantially reduce this fraction. A network-based criticality score was further developed to identify and prioritise object populations whose removal has the potential to improve the conditions for the existence of real solutions across the orbital network.

Together, these findings provide a theoretical framework for understanding, quantifying and managing orbital carrying capacity, accounting for both the evolution of the physical properties of space objects and the interactions between orbital regions.

# 5 Methods

The methods section will be structured as follows. First, we briefly introduce the NEtwork model for Space SustainabilitY (NESSY). We then derive the averaged system equations from the stochastic dynamic network model, incorporating the variation in the physical properties of resident objects. Finally, we derive the analytical solutions for one node system.

## 5.1 Averaged System Equations with Time-dependent Coefficients

### 5.1.1 Averaged Variation in number of objects

In the case of a simple lattice network, in which the LEO environment is divided in orbit shells and inclination bins, and no launch traffic, Eq.(1) the variation of the number of objects in a Payload node $P_i$, Upper Stages node $U_i$, Non-maneuverable satellites node $N_i$, and Fragments node $F_i$ can be written as follows:

$$
\begin{array}{l}
\Delta x_{P_i} = -\sum_j \left( \Delta_{P_iU_j}^{CAM} + \Delta_{P_iN_j}^{CAM} + \Delta_{P_iF_j}^{CAM} + \Delta_{P_iP_j}^{CAM} \right) - \Delta_{P_i}^{EOL}, \\
\Delta x_{U_i} = -\varepsilon_{U_i}^{-} + \varepsilon_{U_i}^{+} - \sum_j \Delta_{U_iP_j}^{CAM} - \sum_j (\Delta_{U_iN_j} + \Delta_{U_iF_j} + \Delta_{U_iU_j}), \\
\Delta x_{N_i} = -\varepsilon_{N_i}^{-} + \varepsilon_{N_i}^{+} - \sum_j \Delta_{N_iP_j}^{CAM} - \sum_j (\Delta_{N_iN_j} + \Delta_{N_iF_j} + \Delta_{N_iU_j}) + \Delta_{P_i}^{\gamma}, \\
\Delta x_{F_i} = -\varepsilon_{F_i}^{-} + \varepsilon_{F_i}^{+} - \sum_j \Delta_{F_iP_j}^{CAM} - \sum_j (\Delta_{F_iN_j} + \Delta_{F_iF_j} + \Delta_{F_iU_j}) + \sum_j \Omega_j^{F_i}.
\end{array}
\tag{63}
$$

where $\varepsilon_{s_i}^{-}$ represents the number of objects decaying from node $S_i$ due to the atmospheric drag, $\varepsilon_{S_i}^{+}$ represents the variation of number of objects in node $S_i$ due to objects decayed from the higher shells. $\Delta_{P_i}^{EOL}$ is the decrease in payload population due to the End of Life (EOL), and $\Delta_{P_i}^{\gamma}$ is increase in non-maneuverable satellites due to Post Mission Disposal (PMD) failure of payloads. The term $\sum_j \Omega_j^{F_i}$ is the collection of all the flows of fragments generated by all collisions in all sites affecting node $F_i$. The general Poisson jump process $\Delta_{S_iS_j}$ represents the number of collision between $S_i$ and $S_j$, while $\Delta_{S_iS_j}^{CAM}$ represents the number of collisions subject to the successful execution of Collision Avoidance Manoeuvres

$$
\Delta_{S_iS_j}^{CAM} = \int_{t_k}^{t_{k+1}} d\mathcal{N}(\alpha_{S_iS_j} \tau_{S_iS_j} \Delta t_k), \tag{64}
$$

where $\alpha_{S_iS_j}$ is determined by the successful rate of CAM $s_{CAM}$:

$$
\alpha_{S_iS_j} = \begin{cases}
(1 - s_{CAM})^2 & \text{if both } S_i \text{ and } S_j \text{ are } P, \\
(1 - s_{CAM}) & \text{if either } S_i \text{ or } S_j \text{ is } P, \\
1 & \text{else}
\end{cases}
\tag{65}
$$

and $\tau_{S_iS_j}$ represents the mean collision rate between node $S_i$ and node $S_j$

$$\tau_{S_iS_j} = \frac{x_{S_i}x_{S_j}\Delta v_c\sigma_{S_iS_j}}{\max(V_{S_i}, V_{S_j})}, \tag{66}$$

where $x_{S_i}$ and $x_{S_j}$ are the number of objects respectively in nodes $S_i$ and $S_j$, $\sigma_{S_iS_j}$ is the average cross-section area of the colliding objects, $\Delta v_c$ is the average collision velocity and the collision is assumed to happen in the smaller between volumes $V_{S_i}$ and $V_{S_j}$. Note that when $S_i = S_j$ , $x_{S_j} = (x_{S_i} - 1)/2$.

We can now average both sides of Eq. (63) over all the realisations of $\mathbf{X}_k = [x_{P_1}, x_{U_1}, x_{N_1}, x_{F_1}..., x_{P_i}, x_{U_i}, x_{N_i}, x_{F_i}, ..., x_{P_n}, x_{U_n}, x_{N_n}, x_{F_n}]^T$. Consider the lifetime of payload $T_L$, failure rate of PMD $\gamma$. We can derive the averaged equation for payloads

$$\Delta\hat{x}_{P_i} = -\sum_j \left(\alpha_{P_iU_j}\tau_{P_iU_j} + \alpha_{P_iN_j}\tau_{P_iN_j} + \alpha_{P_iF_j}\tau_{P_iF_j} + \alpha_{P_iP_j}\tau_{P_iP_j}\right)\Delta t - \frac{1}{T_L}\hat{x}_{P_i}\Delta t, \tag{67}$$

the averaged equation for Upper stages

$$\Delta\hat{x}_{U_i} = a_{U_i}\hat{x}_{U_i}\Delta t - \sum_{j\in\mathcal{U}_i} a_{U_j}^{U_i}\hat{x}_{U_j}\Delta t - \sum_j \alpha_{U_iP_j}\tau_{U_iP_j}\Delta t - \sum_j(\tau_{U_iN_j} + \tau_{U_iF_j} + \tau_{U_iU_j})\Delta t, \tag{68}$$

the averaged equation for Non-maneuverable satellites

$$\begin{array}{l}
\Delta\hat{x}_{N_i} = a_{N_i}\hat{x}_{N_i}\Delta t - \sum_{j\in\mathcal{N}_i} a_{N_j}^{N_i}\hat{x}_{N_j}\Delta t - \sum_j \alpha_{N_iP_j}\tau_{N_iP_j}\Delta t - \\
\sum_j(\tau_{N_iN_j} + \tau_{N_iF_j} + \tau_{N_iU_j})\Delta t + \frac{\gamma}{T_L}\hat{x}_{P_i}\Delta t,
\end{array} \tag{69}$$

The collision-related terms in the averaged equations for fragments are more involved. We therefore distinguish between two types of collision contributions: self-collisions occurring within the node itself and cross-collisions occurring between different nodes.

$$\begin{array}{l}
\Delta\hat{x}_{F_i} = a_{F_i}\hat{x}_{F_i}\Delta t - \sum_{j\in\mathcal{U}_i} a_{F_j}^{F_i}\hat{x}_{F_j}(t_k)\Delta t + \left(\sum_{S_l\in\mathcal{S}}\sum_l \alpha_{S_lS_l}\tau_{S_lS_l}\zeta_{S_lS_l}\xi_{S_lS_l}^{F_i} - 2\tau_{F_iF_i}\right)\Delta t + \\
\left(\sum_{S_j\in\mathcal{S}}\sum_{S_k\in\mathcal{S}}\sum_j\sum_{\substack{k \\ S_k\neq S_j}} \alpha_{S_jS_k}\tau_{S_jS_k}\zeta_{S_jS_k}\xi_{S_jS_k}^{F_i} - \tau_{F_iF_i}\right)\Delta t,
\end{array} \tag{70}$$

where $\tau_{S_jS_k}$ represents the collision rate between node $S_j$ and node $S_k$, and $\zeta_{S_jS_k}$ represents the number of new fragments generated per collision between node $S_j$ and node $S_k$, the quantity $\xi_{S_iS_k}^{S_j}$ indicates the fraction of fragments flowing from to node $S_j$ after the collision between node $S_i$ and node $S_k$.

Eq.(70) can be written in a compact form:

$$\Delta\hat{x}_{S_i} = \phi_{S_i}^{\mathcal{D}-} + \phi_{S_i}^{\mathcal{D}+} + \phi_{S_i}^{\mathcal{C}_{\text{self}}} + \phi_{S_i}^{\mathcal{C}_{\text{cross}}} + \phi_{S_i}^{\mathcal{PMD}} \tag{71}$$

where $\phi_{S_i}^{\mathcal{D}-}$ represents average outflow due to decay from the node $S_i$, $\phi_{S_i}^{\mathcal{D}+}$ represents average inflow due to decay from higher shells, $\phi_{S_i}^{\mathcal{C}_{\text{self}}}$ represents average inflow and outflow induced by self-collisions, and $\phi_{S_i}^{\mathcal{C}_{\text{cross}}}$ represents average inflow and outflow induced by cross-collisions. $\phi_{S_i}^{\mathcal{PMD}}$ represents the average variation due to the PMD, which is only applicable to payloads and non-maneuverable nodes.

In the following we will explain each term in detail.

**Average outflow due to decay** $\phi_{S_i}^{\mathcal{D}-}$. The average outflow due to decay is

$$\phi_{S_i}^{\mathcal{D}-} = -a_{S_i}\hat{x}_{S_i}\Delta t \tag{72}$$

where $a_{S_i}$ represents the overall decay rate of node $S_i$, such that the fraction of the objects being removed from node $S_i$ per unit time. One challenge must be taken into account the spatially non-uniform decay rates: the decay rate varies across altitudes within node $S_i$, particularly for nodes spanning a wide altitude range.

For one object, the time derivative of the specific energy at time $t_k$ is

$$\dot{\epsilon} = \frac{\mu\dot{a}}{2a_{SMA}^2} = \frac{\mathbf{Fv}}{m} = -\frac{1}{2m}\rho C_d v^3 A \Rightarrow \dot{a} = \frac{a_{SMA}^2\rho C_d v^3 A}{m\mu} \tag{73}$$

where $v = \sqrt{\mu/a_{SMA}^3}$ and $a_{SMA}$ is the semi-major axis. Consider the semi-major axis change rate for one object at time $t_k$

$$\dot{a}(t_k) = \frac{a_{SMA}^2\rho(t_k)C_d v^3 A}{m\mu} \tag{74}$$

The upper bound for the estimated time for an object being removed from the current shell is

$$T(t_k) = \frac{a_{SMA} - R_{\oplus} - h_{min}}{\dot{a}(t_k)} \tag{75}$$

where $h_{min}$ represents the lower bound altitude of the current shell. Therefore, the decay rate is

$$a_{S_i}(t_k) = \frac{1}{T(t_k)} = \frac{\dot{a}_{SMA}(t_k)}{a_{SMA} - R_{\oplus} - h_{min}} = \frac{a_{SMA}^2\rho(t_k)C_d v^3 A}{(a_{SMA} - R_{\oplus} - h_{min})m\mu} \tag{76}$$

To consider the variant altitude of the objects in one shell, here we distribute N objects evenly across the shell and initialize their eccentricity to zero. The physical parameters are set to the mean values derived from the current population of each species. We then compute the decay rate of each of the N objects using Eq. (76) and take the median of these values.

**Average inflow due to decay from higher shells** $\phi_{S_i}^{\mathcal{D}+}$. Assuming that the influx of node $S_i$ due to the decay from node $S_j$ is proportional to number of objects in node $S_j$, the value of $\phi_{S_i}^{\mathcal{D}+}$ can be written as

$$\phi_{S_i}^{\mathcal{D}+} = -\sum_{j\in\mathcal{U}_i} a_{S_j}^{S_i}\hat{x}_{S_j}\Delta t, \quad \mathcal{U}_i = \{\, i + \nu n_\omega \mid \nu \in \mathbb{Z},\ 1 \leq \nu \leq \left\lfloor \frac{n-i}{n_\omega} \right\rfloor \} \tag{77}$$

where $a_{S_j}^{S_i}$ represents the decay rate from node $S_j$ to node $S_i$. $n_\omega$ represents the number of inclination bins in each orbital shell, and $\mathcal{U}_i$ represents the set of all sites located in higher orbital shells than site $i$ while having an identical inclination range. The expression of $a_{s_j}^{s_i}$ can be derived based on $\left(a_{S_1}, ..., a_{S_i}, ..., a_{S_j}\right)$

$$
a_{s_j}^{s_i} = \begin{cases} \prod_{\substack{k \in \mathcal{U}_i \\ k \leq j}} (-a_{s_k}) \ (1 + a_{s_i}), & j \in \mathcal{U}_i \\ 0, \quad \text{otherwise} \end{cases} \tag{78}
$$

**Average inflow or outflow induced by self-collisions** $\phi_{S_i}^{\mathcal{C}_{\textbf{self}}}$. The average variation of objects due to self collisions in each node is

$$
\phi_{S_i}^{\mathcal{C}_{\text{self}}} = \sum_{S_l \in \mathcal{S}} \sum_{l} b_{S_l S_l}^{S_i} \hat{x}_{S_l}^2 \Delta t \tag{79}
$$

where $b_{S_l S_l}^{S_i}$ represents the increase rate of the objects in node $S_i$ due to the self-collisions in node $S_l$

$$
b_{S_l S_l}^{S_i} = \frac{\alpha_{S_l S_l} \tau_{S_l S_l} \zeta_{S_l S_l} \xi_{S_l S_l}^{F_i}}{\hat{x}_{S_l}^2} (S_i = F_i) - \frac{2 \alpha_{S_l S_l} \tau_{S_l S_l}}{\hat{x}_{S_l}^2} (l = i) \tag{80}
$$

**Average inflow or outflow induced by cross-collisions** $\phi_{S_i}^{\mathcal{C}_{\textbf{cross}}}$. The average number of objects due to cross-collisions among nodes is

$$
\phi_{S_i}^{\mathcal{C}_{\text{cross}}} = \sum_{S_j \in \mathcal{S}} \sum_{S_k \in \mathcal{S}} \sum_{j} \sum_{\substack{k \\ S_k \neq S_j}} c_{S_j S_k}^{S_i} \hat{x}_{S_j} \hat{x}_{S_k} \Delta t \tag{81}
$$

where $c_{S_j S_k}^{S_i}$ represents the increase rate of the objects in node $S_i$ due to the cross-collisions between node $S_j$ and node $S_k$

$$
c_{S_j S_k}^{S_i} = \frac{\alpha_{S_j S_k} \tau_{S_j S_k} \zeta_{S_j S_k} \xi_{S_j S_k}^{F_i}}{\hat{x}_{S_j} \hat{x}_{S_k}} (S_i = F_i) - \frac{\alpha_{S_j S_k} \tau_{S_j S_k}}{\hat{x}_{S_j} \hat{x}_{S_k}} \left((j = i) + (k = i)\right), S_j \neq S_k \tag{82}
$$

**Average variation due to PMD** $\phi_{S_i}^{\mathcal{PMD}}$.

$$
\phi_{S_i}^{\mathcal{PMD}} = k_{S_i} \hat{x}_{P_i} \Delta t \tag{83}
$$

where

$$
k_{S_i} = -\frac{1}{T_L} (S_i = P_i) + \frac{\gamma}{T_L} (S_i = N_i) \tag{84}
$$

In summary, we can write the average equations for each node $S_i$ as:

$$
\begin{array}{l}
\Delta \hat{x}_{S_i} = a_{S_i} \hat{x}_{S_i} \Delta t - \sum_{j \in \mathcal{U}_i} a_{S_j}^{S_i} \hat{x}_{S_j} \Delta t + \sum_{S_l \in \mathcal{S}} \sum_{l} b_{S_l S_l}^{S_i} \hat{x}_{S_l}^2 \Delta t + \\
\sum_{S_j \in \mathcal{S}} \sum_{S_k \in \mathcal{S}} \sum_{j} \sum_{\substack{k \\ S_k \neq S_j}} c_{S_j S_k}^{S_i} \hat{x}_{S_j} \hat{x}_{S_k} \Delta t + k_{S_i} \hat{x}_{P_i} \Delta t
\end{array} \tag{85}
$$

With $\hat{\mathbf{X}} = [\hat{x}_{P_1}, \hat{x}_{U_1}, \hat{x}_{N_1}, \hat{x}_{F_1} ..., \hat{x}_{P_i}, \hat{x}_{U_i}, \hat{x}_{N_i}, \hat{x}_{F_i}, ..., \hat{x}_{P_n}, \hat{x}_{U_n}, \hat{x}_{N_n}, \hat{x}_{F_n}]^T$, a compact form of averaged variation in node Eq.(85) is

$$\Delta \hat{x}_{S_i} = \mathbf{A}_{out}^{S_i} \hat{\mathbf{X}} \Delta t + \hat{\mathbf{X}}^T \mathbf{B}^{S_i} \hat{\mathbf{X}} \Delta t + \hat{\mathbf{X}}^T \mathbf{C}^{S_i} \hat{\mathbf{X}} \Delta t - \mathbf{A}_{in}^{S_i} \hat{\mathbf{X}} \Delta t + \mathbf{K}^{S_i} \hat{\mathbf{X}} \Delta t \tag{86}$$

where

$$\mathbf{A}_{out}^{S_i} = [0, ..., a_{S_i}, ..., 0], \quad \mathbf{A}_{out}^{S_i} \in \mathbb{R}^{1 \times 4n} \tag{87}$$

$$\mathbf{A}_{in}^{S_i} = \left[ a_{P_1}^{S_i}, a_{U_1}^{S_i}, a_{N_1}^{S_i}, a_{F_1}^{S_i}, ..., a_{P_j}^{S_i}, a_{U_j}^{S_i}, a_{N_j}^{S_i}, a_{F_j}^{S_i}, ..., a_{P_n}^{S_i}, a_{U_n}^{S_i}, a_{N_n}^{S_i}, a_{F_n}^{S_i} \right], \quad \mathbf{A}_{in}^{S_i} \in \mathbb{R}^{1 \times 4n} \tag{88}$$

$$\begin{aligned} \mathbf{B}^{S_i} = & \operatorname{diag} \left( b_{P_1P_1}^{S_i}, b_{U_1U_1}^{S_i}, b_{N_1N_1}^{S_i}, b_{F_1F_1}^{S_i}, ..., b_{P_lP_l}^{S_i}, b_{U_lU_l}^{S_i}, b_{N_lN_l}^{S_i}, b_{F_lF_l}^{S_i}, ..., b_{P_nP_n}^{S_i}, b_{U_nU_n}^{S_i}, b_{N_nN_n}^{S_i}, b_{F_nF_n}^{S_i} \right), \\ & \mathbf{B}^{S_i} \in \mathbb{R}^{4n \times 4n} \end{aligned} \tag{89}$$

$$\mathbf{C}^{S_i} = \begin{bmatrix}
0 & c_{P_1U_1}^{S_i} & c_{P_1N_1}^{S_i} & c_{P_1F_1}^{S_i} & ... & c_{P_1P_n}^{S_i} & c_{P_1U_n}^{S_i} & c_{P_1N_n}^{S_i} & c_{P_1F_n}^{S_i} \\
0 & 0 & c_{P_2N_1}^{S_i} & c_{U_1F_1}^{S_i} & ... & c_{U_1P_n}^{S_i} & c_{U_1U_n}^{S_i} & c_{U_1N_n}^{S_i} & c_{U_1F_n}^{S_i} \\
0 & 0 & 0 & c_{N_1F_1}^{S_i} & ... & c_{N_1P_n}^{S_i} & c_{N_1U_n}^{S_i} & c_{N_1N_n}^{S_i} & c_{N_1F_n}^{S_i} \\
0 & 0 & 0 & 0 & ... & c_{F_1P_n}^{S_i} & c_{F_1U_n}^{S_i} & c_{F_1N_n}^{S_i} & c_{F_1F_n}^{S_i} \\
... & ... & ... & ... & 0 & ... & ... & ... & ... \\
... & ... & ... & ... & ... & 0 & c_{P_nU_n}^{S_i} & c_{P_nN_n}^{S_i} & c_{P_nF_n}^{S_i} \\
... & ... & ... & ... & ... & 0 & 0 & c_{U_nN_n}^{S_i} & c_{U_nF_n}^{F_i} \\
... & ... & ... & ... & ... & 0 & 0 & 0 & c_{N_nF_n}^{S_i} \\
... & ... & ... & ... & ... & 0 & 0 & 0 & 0
\end{bmatrix}, \quad \mathbf{C}^{S_i} \in \mathbb{R}^{4n \times 4n} \tag{90}$$

$$\mathbf{K}^{S_i} = \mathbf{e}_{\mathbf{S_i}}^{\mathbf{T}} \mathbf{K}, \quad \mathbf{K}^{S_i} \in \mathbb{R}^{1 \times 4n} \tag{91}$$

where $\mathbf{e}_{S_i}$ is the unit vector corresponding to node $S_i$, and $\mathbf{K}$ is expressed in block form as

$$\mathbf{K} = \begin{bmatrix}
\mathbf{K}_1 & \mathbf{0} & \cdots & \mathbf{0} \\
\mathbf{0} & \mathbf{K}_2 & \cdots & \mathbf{0} \\
\vdots & \vdots & \ddots & \vdots \\
\mathbf{0} & \mathbf{0} & \cdots & \mathbf{K}_n
\end{bmatrix} = \operatorname{diag}(\mathbf{K}_1, \mathbf{K}_2, \ldots, \mathbf{K}_n), \tag{92}$$

with each $4 \times 4$ block for a certain orbital region having:

$$\mathbf{K}_i = \begin{bmatrix}
k_{P_i} & 0 & 0 & 0 \\
0 & 0 & 0 & 0 \\
0 & 0 & 0 & 0 \\
k_{N_i} & 0 & 0 & 0
\end{bmatrix}, \qquad i = 1, \ldots, n. \tag{93}$$

Eq. (86) can then be extended to the whole network by defining a $\mathbf{T}^{S_i}$ for each nodes $S_i$ and assembling all the vectors together into a single matrix:

$$\Delta \hat{\mathbf{X}}(t_k) = \mathbf{T}(t_k, \hat{\mathbf{X}}(t_k)) \hat{\mathbf{X}}(t_k) = \left( \mathbf{A}(t_k) + \mathbf{D} \left( t_k, \hat{\mathbf{X}}(t_k) \right) + \mathbf{K}(t_k) \right) \hat{\mathbf{X}}(t_k) \Delta t \tag{94}$$

where $\mathbf{A}$ includes the contributions from decay

$$\mathbf{A} = \begin{bmatrix} \mathbf{A}^{P_1} \\ ... \\ \mathbf{A}^{S_i} \\ ... \\ \mathbf{A}^{F_n} \end{bmatrix} = \begin{bmatrix} \mathbf{A}^{P_1}_{out} - \mathbf{A}^{P_1}_{in} \\ ... \\ \mathbf{A}^{S_i}_{out} - \mathbf{A}^{S_i}_{in} \\ ... \\ \mathbf{A}^{F_n}_{out} - \mathbf{A}^{F_n}_{in} \end{bmatrix}, \quad \mathbf{A} \in \mathbb{R}^{4n \times 4n} \tag{95}$$

$\mathbf{D}$ includes the contributions from collisions

$$\mathbf{D}\left(\mathbf{X}\right) = \begin{bmatrix} \mathbf{D}^{P_1}\left(\hat{\mathbf{X}}\right) \\ ... \\ \mathbf{D}^{S_i}\left(\hat{\mathbf{X}}\right) \\ ... \\ \mathbf{D}^{F_n}\left(\hat{\mathbf{X}}\right) \end{bmatrix} = \begin{bmatrix} \hat{\mathbf{X}}^T \mathbf{Q}^{P_1} \\ ... \\ \hat{\mathbf{X}}^T \mathbf{Q}^{S_i} \\ ... \\ \hat{\mathbf{X}}^T \mathbf{Q}^{F_n} \end{bmatrix}, \quad \mathbf{D}\left(\hat{\mathbf{X}}\right) \in \mathbb{R}^{4n \times 4n} \tag{96}$$

with $\mathbf{Q}^{S_i} = \mathbf{B}^{S_i} + \frac{1}{2}\left(\mathbf{C}^{S_i} + \mathbf{C}^{S_i T}\right), \quad \mathbf{Q}^{S_i} \in \mathbb{R}^{4n \times 4n}$. $\mathbf{T}(\hat{\mathbf{X}}(t_k))$ is a state dependent adjacency matrix of the averaged system equations of the network. At each discrete time step the eigendecomposition of $\mathbf{T}$ provides a measure of the speed at which the network evolves.

**Fragment flow fraction** $\xi$

Consider a velocity increment $\Delta V$ generated by a fragmentation event. The direction of this velocity perturbation is characterised by angles $\beta$ and $\varphi$, yielding the tangential, radial and normal velocity components:

$$\Delta v_t = \Delta V \cos\beta \cos\varphi \tag{97}$$

$$\Delta v_r = \Delta V \cos\beta \sin\varphi \tag{98}$$

$$\Delta v_n = \Delta V \sin\beta \tag{99}$$

Assume a circular orbit with semi-major axis of $a_0$ and inclination $i_0$, then the semi-major axis after applying $\Delta V$ is

$$a_f = \left[\frac{2}{a_0} - \frac{(v_0 + \Delta v_t)^2 + \Delta v_r^2 + \Delta v_n^2}{\mu}\right]^{-1} \tag{100}$$

the eccentricity is

$$e_f = \sqrt{\left[\frac{(v_0 + \Delta v_t)^2 + \Delta v_n^2}{v_0^2} - 1\right]^2 + \frac{\Delta v_r^2\left[(v_0 + \Delta v_t)^2 + \Delta v_n^2\right]}{v_0^4}} \tag{101}$$

the inclination is

$$i_f = \arccos\left[\frac{(v_0 + \Delta v_T)\cos i_0 - \Delta v_N \sin i_0 \cos u_0}{\sqrt{(v_0 + \Delta v_T)^2 + \Delta v_N^2}}\right] \tag{102}$$

Then, the fraction of residence time of a given orbit $[a_f(\Delta V), e_f(\Delta V)]$ in orbital shell $\nu$ is

$$w_\nu(\Delta V) = \frac{g(\theta_{\nu+1}, e_f(\Delta V)) - g(\theta_\nu, e_f(\Delta V))}{\pi}, \tag{103}$$

where $\theta_\nu$ is the phase angle corresponding to where the orbit crosses the lower edge of the $\nu$-th shell. And

$$g(\theta, e) = 2\arctan\left[\left(\frac{1-e}{1+e}\right)^{\frac{1}{2}} \tan\frac{\theta}{2}\right] - \frac{e(1-e^2)^{\frac{1}{2}}\sin\theta}{1 + e\cos\theta} \tag{104}$$

If we sample $\beta \in [0, 2\pi]$ and $\gamma \in [0, \pi]$ with $N$ discrete steps for each angle, the averaged fraction of residence time in $\nu$-th shell after $\Delta V$ perturbation is

$$\overline{w_\nu}(\Delta V) = \frac{\sum_k^N \sum_l^N w_\nu(\Delta V, \beta_k, \varphi_l)}{N^2} \tag{105}$$

Now we can also derive the probability of $\Delta V$ analytically based on NASA's breakup model [21]. Given a velocity increment interval $\Delta V \in [\underline{v}, \overline{v}]$, the corresponding interval in the logarithmic space is

$$\log_{10} \underline{v} \leq Y \leq \log_{10} \overline{v} \tag{106}$$

The probability of velocity increment falls within the interval $[\underline{v}, \overline{v}]$ is

$$P(\underline{v} \leq \Delta V \leq \overline{v}) = \Phi\left(\frac{\log_{10} \overline{v} - \mu_Y}{\sigma_Y}\right) - \Phi\left(\frac{\log_{10} \underline{v} - \mu_Y}{\sigma_Y}\right) \tag{107}$$

where $\Phi(\cdot)$ denotes the cumulative distribution function (CDF) of the standard normal distribution.

For spacecraft fragments with characteristic length $L_c > 11$ cm, the NASA breakup model assumes that the logarithm of the area-to-mass ratio follows a two-component Gaussian mixture distribution,

$$X \sim \alpha\,\mathcal{N}(\mu_1, \sigma_1^2) + (1 - \alpha)\,\mathcal{N}(\mu_2, \sigma_2^2) \tag{108}$$

where

$$X = \log_{10}\left(\frac{A}{M}\right). \tag{109}$$

Since

$$Y = \log_{10}(\Delta V) = 0.9X + 2.9 + \varepsilon \tag{110}$$

with

$$\varepsilon \sim \mathcal{N}(0, 0.4^2) \tag{111}$$

the random variable $Y$ also follows a Gaussian mixture distribution,

$$Y \sim \alpha\,\mathcal{N}(m_1, s_1^2) + (1-\alpha)\,\mathcal{N}(m_2, s_2^2) \tag{112}$$

where

$$m_i = 0.9\mu_i + 2.9, \tag{113}$$

and

$$s_i = \sqrt{0.81\sigma_i^2 + 0.16}, \qquad i = 1, 2. \tag{114}$$

Therefore, the probability that the velocity increment falls within the interval $[\underline{v}, \overline{v}]$ is

$$\begin{aligned} P(\underline{v} \leq \Delta V \leq \overline{v}) = {} & \alpha \left[ \Phi\left( \frac{\log_{10} \overline{v} - m_1}{s_1} \right) - \Phi\left( \frac{\log_{10} \underline{v} - m_1}{s_1} \right) \right] \\ & + (1-\alpha) \left[ \Phi\left( \frac{\log_{10} \overline{v} - m_2}{s_2} \right) - \Phi\left( \frac{\log_{10} \underline{v} - m_2}{s_2} \right) \right], \end{aligned} \tag{115}$$

Divide the range $[0, 10000]$ m/s into $N$ equal subintervals. The probability density corresponding to the midpoint of the $i$-th interval is approximated as

$$f(\Delta V_i) \approx \frac{P(\underline{v_i} \leq \Delta V \leq \overline{v_i})}{\overline{v_i} - \underline{v_i}} \tag{116}$$

Combined with Eq. (103), one can derive the expectation of the fraction of residence time within shell $\nu$ by

$$\mathbb{E}(w_\nu) = \int \overline{w}_\nu(\Delta V_i) f(\Delta V_i) d\Delta V_i \approx \sum_i^N \overline{w}_\nu(\Delta V_i) f(\Delta V_i)(\overline{v_i} - \underline{v_i}) \tag{117}$$

where subintervals $[\underline{v_i}, \overline{v_i}]$ are obtained by evenly partitioning the velocity range $[0, 10000]$ m/s into $N = 100$ segments.

### 5.1.2 Averaged Variation in physical properties

The variation in physical properties mainly arise from three processes:

- Decay: The physical properties of objects are not necessarily the same across different nodes, even when only fragments are considered. Orbital decay can therefore change the average size and mass of objects within a node, as objects with different physical properties are transferred from higher-altitude shells.
- PMD: A payload that fails to complete post-mission disposal is transferred to the non-manoeuvrable satellite. Since its physical properties may differ from those of the non-manoeuvrable objects already present in the destination node, this transfer can change the average physical properties of the node.

- Collision: Fragments generated by collisions in different nodes may have different densities. When these fragments are transferred to another node, their physical properties cannot, in general, be assumed to be the same as those of the fragments already present in the destination node.

In the following, we first derive the average length, mass, and area-to-mass ratio of newly generated fragments based on the formations presented in NASA's breakup model. We then describe how the averaged physical properties of each node are updated as the population evolves, and show how these updated properties are used to update the coefficients of the system equations.

**Average length of new fragments**

The averaged physical properties of new fragments can be derived the from NASA's breakup model, where the number of new fragments per collision with the length larger than $L_c$ is

$$N_{S_iS_j} = 0.1(\hat{m}_{S_i} + \hat{m}_{S_j})^{0.75} L_c^{-1.71} \tag{118}$$

Assume Differentiating the cumulative fragment distribution yields the differential fragment-site distribution

$$\frac{dN}{dL_c} = 0.1(\hat{m}_{S_i} + \hat{m}_{S_j})^{0.75}(-1.71)L_c^{-2.71} \tag{119}$$

then the average characteristic length over a specified interval is then obtained by

$$\hat{L} = \frac{\int_{L_1}^{L_2} L_c dN}{\int_{L_1}^{L_2} dN} = \frac{\int_{L_1}^{L_2} L_c^{-1.71} dL_c}{\int_{L_1}^{L_2} L_c^{-2.71} dL_c} = \frac{1.71(L_2^{-0.71} - L_1^{-0.71})}{0.71(L_2^{-1.71} - L_1^{-1.71})}. \tag{120}$$

$$\hat{L^2} = \frac{\displaystyle\int_{L_1}^{L_2} L_c^2 L_c^{-2.71}\,\mathrm{d}L_c}{\displaystyle\int_{L_1}^{L_2} L_c^{-2.71}\,\mathrm{d}L_c} = \frac{1.71}{0.29}\frac{(L_2^{0.29} - L_1^{0.29})}{(L_1^{-1.71} - L_2^{-1.71})}. \tag{121}$$

Consider $L_2$ as the maximum length of the object involved in the collision

$$L_2 = 2\max(\hat{r}_{S_i}, \hat{r}_{S_j}) \tag{122}$$

Given the cross-section area $A$ at the current step, which defines the maximum length of the new fragments $L_2 = \sqrt{A}$, the average cross-section area of new fragments $\hat{A}_{nf}$ is

$$\hat{A}_{nf} = \hat{L^2}/4 = \frac{1.71}{0.29}\frac{(\sqrt{A}^{0.29} - L_1^{0.29})}{(L_1^{-1.71} - \sqrt{A}^{-1.71})} \tag{123}$$

**Averaged mass of new fragments**

Consider the mass conservation before and after the collision, the averaged mass of the new fragments per collision can be simply computed by

$$\hat{m}_{S_iS_j} = \frac{m_{S_i} + m_{S_j}}{N_{S_iS_j}} \tag{124}$$

**Average area to mass ratio of new fragments**

$$\hat{AM} = \frac{\displaystyle\int_{L_{\min}}^{L_{\max}} \mathbb{E}\left[\left.\frac{A}{M}\right| L_c\right] L_c^{-2.71}\,\mathrm{d}L_c}{\displaystyle\int_{L_{\min}}^{L_{\max}} L_c^{-2.71}\,\mathrm{d}L_c}. \tag{125}$$

$$= \frac{1.71}{L_{\min}^{-1.71} - L_{\max}^{-1.71}} \int_{L_{\min}}^{L_{\max}} \mathbb{E}\left[\left.\frac{A}{M}\right| L_c\right] L_c^{-2.71}\,\mathrm{d}L_c. \tag{126}$$

let $\lambda_c = \log_{10} L_c$ then we have

$$\hat{AM} = \frac{1.71 \ln 10}{10^{-1.71\lambda_{\min}} - 10^{-1.71\lambda_{\max}}} \int_{\lambda_{\min}}^{\lambda_{\max}} g(\lambda_c)\, 10^{-1.71\lambda_c}\,\mathrm{d}\lambda_c. \tag{127}$$

where

$$g(\lambda_c) = \mathbb{E}\left[\left.\frac{A}{M}\right| \lambda_c\right] \tag{128}$$

$$= \alpha(\lambda_c)\, 10^{\mu_1(\lambda_c)} \exp\left[\frac{(\ln 10)^2}{2}\sigma_1^2(\lambda_c)\right] + [1 - \alpha(\lambda_c)]\, 10^{\mu_2(\lambda_c)} \exp\left[\frac{(\ln 10)^2}{2}\sigma_2^2(\lambda_c)\right] \tag{129}$$

Note that the area-to-mass ratio is determined using a separate empirical relationship from the NASA Standard Breakup Model for a given characteristic length. The area to mass ratio of new fragments doesn't simply equal to the fraction of area and mass.

**Variation in averaged physical properties**

With each pair of the node $(S_i, S_j)$, we can build a matrix $\hat{\mathbf{R}}_{nf}$, $\hat{\mathbf{R}}^2_{nf}$, $\hat{\mathbf{M}}_{nf}$ and $\hat{\mathbf{AM}}_{nf}$ to represents the averaged radius, mass and area-to-mass ratio of the new fragments generated from each pair of collisions.

$$\hat{\mathbf{R}}_{nf}(S_i, S_j) = \hat{L}_{S_iS_j}/2, \qquad \hat{\mathbf{R}}_{nf} \in \mathbb{R}^{4n\times 4n} \tag{130}$$

$$\hat{\mathbf{R}}^2_{nf}(S_i, S_j) = \hat{L^2}_{S_iS_j}/4, \qquad \hat{\mathbf{R}}^2_{nf} \in \mathbb{R}^{4n\times 4n} \tag{131}$$

$$\hat{\mathbf{M}}_{nf}(S_i, S_j) = \hat{m}_{S_iS_j}, \qquad \hat{\mathbf{M}}_{nf} \in \mathbb{R}^{4n\times 4n} \tag{132}$$

$$(\hat{\mathbf{AM}})_{nf}(S_i, S_j) = (\hat{AM})_{S_iS_j}, \qquad \hat{\mathbf{AM}}_{nf} \in \mathbb{R}^{4n\times 4n} \tag{133}$$

With Eq.(86), one can derive the variation in physical property in node $S_i$

$$\Delta r_{S_i} = \mathbf{A}^{S_i}(\hat{\mathbf{X}} \odot \hat{\mathbf{R}})\Delta t + \mathbf{D}_R^{S_i}\hat{\mathbf{X}}\Delta t \tag{134}$$

$$\Delta m_{S_i} = \mathbf{A}^{S_i}(\hat{\mathbf{X}} \odot \hat{\mathbf{M}})\Delta t + \mathbf{D}_M^{S_i}\hat{\mathbf{X}}\Delta t \tag{135}$$

$$\Delta (AM)_{S_i} = \mathbf{A}^{S_i}(\hat{\mathbf{X}} \odot \hat{\mathbf{AM}})\Delta t + \mathbf{D}_{AM}^{S_i}\hat{\mathbf{X}}\Delta t \tag{136}$$

where

$$\begin{cases} \mathbf{A}^{S_i} = \mathbf{A}_{out}^{S_i} - \mathbf{A}_{in}^{S_i} \\ \mathbf{D}_R^{S_i} = \hat{\mathbf{X}}^T(\mathbf{Q}^{S_i} \odot \hat{\mathbf{R}}_{nf}), \quad \mathbf{D}_R^{S_i} \in \mathbb{R}^{1\times 4n} \\ \mathbf{D}_M^{S_i} = \hat{\mathbf{X}}^T(\mathbf{Q}^{S_i} \odot \hat{\mathbf{M}}_{nf}), \quad \mathbf{D}_M^{S_i} \in \mathbb{R}^{1\times 4n} \\ \mathbf{D}_{AM}^{S_i} = \hat{\mathbf{X}}^T(\mathbf{Q}^{S_i} \odot \hat{\mathbf{AM}}_{nf}), \quad \mathbf{D}_{AM}^{S_i} \in \mathbb{R}^{1\times 4n} \end{cases} \tag{137}$$

Therefore the averaged radius at $t_{k+1}$ is

$$\hat{r}_{S_i}(t_{k+1}) = \frac{\hat{r}_{S_i}(t_k)\hat{x}_{S_i}(t_k) + \Delta r_{S_i}}{\hat{x}_{S_i}(t_{k+1})} \tag{138}$$

the averaged mass at $t_{k+1}$

$$\hat{m}_{S_i}(t_{k+1}) = \frac{\hat{m}_{S_i}(t_k)\hat{x}_{S_i}(t_k) + \Delta m_{S_i}}{\hat{x}_{S_i}(t_{k+1})} \tag{139}$$

and the averaged area-to-mass ratio at $t_{k+1}$

$$\hat{AM}_{S_i}(t_{k+1}) = \frac{\hat{AM}_{S_i}(t_k)\hat{x}_{S_i}(t_k) + \Delta AM_{S_i}}{\hat{x}_{S_i}(t_{k+1})} \tag{140}$$

These quantities govern different physical processes: the cross-sectional area affects collision rates, the mass affects the number of fragments generated by collisions, and the area-to-mass ratio determines the effect of atmospheric drag on orbital decay. Importantly, the average area-to-mass ratio cannot be directly obtained from the average area ($\hat{A} = \pi \hat{r^2}$) and average mass, since $\hat{AM} \neq \hat{A}/\hat{M}$. Therefore, a separate evolution equation is required to capture its evolution. The three evolution equations can be expressed in the following compact form:

$$\begin{aligned} \hat{\mathbf{R}}(t_{k+1}) &= \left[(\mathbf{I} + (\mathbf{A} + \mathbf{K})\,\Delta t)\left(\hat{\mathbf{X}}(t_k) \odot \hat{\mathbf{R}}(t_k)\right) + \mathbf{D}_R(t_k)\hat{\mathbf{X}}(t_k)\Delta t\right] \oslash \hat{\mathbf{X}}(t_{k+1}) \\ \hat{\mathbf{M}}(t_{k+1}) &= \left[(\mathbf{I} + (\mathbf{A} + \mathbf{K})\,\Delta t)\left(\hat{\mathbf{X}}(t_k) \odot \hat{\mathbf{M}}(t_k)\right) + \mathbf{D}_M(t_k)\hat{\mathbf{X}}(t_k)\Delta t\right] \oslash \hat{\mathbf{X}}(t_{k+1}) \\ \hat{\mathbf{AM}}(t_{k+1}) &= \left[(\mathbf{I} + (\mathbf{A} + \mathbf{K})\,\Delta t)\left(\hat{\mathbf{X}}(t_k) \odot \hat{\mathbf{AM}}(t_k)\right) + \mathbf{D}_{AM}(t_k)\hat{\mathbf{X}}(t_k)\Delta t\right] \oslash \hat{\mathbf{X}}(t_{k+1}) \end{aligned} \tag{141}$$

where

$$
\begin{aligned}
\mathbf{D}_R\left(\mathbf{X}\right) &= \left[\mathbf{D}_R^{P_1}\left(\hat{\mathbf{X}}\right), ..., \mathbf{D}_R^{S_i}\left(\hat{\mathbf{X}}\right), ..., \mathbf{D}_R^{F_n}\left(\hat{\mathbf{X}}\right)\right]^T \\
\mathbf{D}_M\left(\mathbf{X}\right) &= \left[\mathbf{D}_M^{P_1}\left(\hat{\mathbf{X}}\right), ..., \mathbf{D}_M^{S_i}\left(\hat{\mathbf{X}}\right), ..., \mathbf{D}_M^{F_n}\left(\hat{\mathbf{X}}\right)\right]^T \\
\mathbf{D}_{AM}\left(\mathbf{X}\right) &= \left[\mathbf{D}_{AM}^{P_1}\left(\hat{\mathbf{X}}\right), ..., \mathbf{D}_{AM}^{S_i}\left(\hat{\mathbf{X}}\right), ..., \mathbf{D}_{AM}^{F_n}\left(\hat{\mathbf{X}}\right)\right]^T
\end{aligned}
\tag{142}
$$

**Time-dependent coefficients in the system equations**

Assume the radius vector $\hat{\mathbf{R}}$, mass vector $\hat{\mathbf{M}}$ and area-to-mass ratio vector $\hat{\mathbf{AM}}$ to represent the physical property of each node. Consider the decay rate expression in Eq.(76), the decay rate of a node is proportional to the area-to-mass ratio. Here we introduce a scaling factor for decay $\eta^{\mathcal{D}}(t_k)$

$$
\mathbf{A}_{out}^{S_i}(t_k) = \eta^{\mathcal{D}}(t_k) \odot \mathbf{A}_{out}^{S_i}(t_0) \tag{143}
$$

where

$$
\eta^{\mathcal{D}}(t_k) = \left[\hat{\mathbf{AM}}(t_k) \oslash \hat{\mathbf{AM}}(t_0)\right] \odot \left[\rho(t_k) \oslash \rho(t_0)\right] \tag{144}
$$

where $\oslash$ denotes element-wise division, and $\mathbf{A}_{out}^{S_i}(t_0)$ is the coefficients computed based on the $\mathbf{AM}(t_0)$ of initial population at $t_0$, and $\rho(t_k)$ is the atmospheric density vector, with each element corresponding to the atmospheric density at the altitude of the respective node at time $t_k$.

And the coefficients matrix $\mathbf{B}^{S_i}$ is computed with the scaling factor for collision $\eta^{\mathcal{C}}(t_k)$

$$
\mathbf{B}^{S_i}(t_k) = \eta^{\mathcal{C}}(t_k) \odot \mathbf{B}^{S_i}(t_0) \tag{145}
$$

where

$$
\eta^{\mathcal{C}}(t_k) = \left[\hat{\mathbf{\Sigma}}(t_k) \oslash \hat{\mathbf{\Sigma}}(t_0)\right] \odot \left[(\hat{\mathbf{M}}(t_k) + \hat{\mathbf{M}}(t_k)^T)^{0.75} \oslash (\hat{\mathbf{M}}(t_0) + \hat{\mathbf{M}}(t_0)^T)^{0.75}\right] \tag{146}
$$

where each entry of $\hat{\mathbf{\Sigma}}(t_k) = [\hat{\sigma}_{S_iS_j}] \in \mathbb{R}^{4n \times 4n}$ represents the average collision cross-sectional area associated with the corresponding pair of nodes. According to Ref. [14], the averaged cross-section of cross collision rate is

$$
\hat{\sigma}_{S_iS_j} = \pi\left(\hat{r_{S_i}^2} + \hat{r_{S_i}^2} + 2\hat{r}_{S_i}\hat{r}_{S_j}\right) \tag{147}
$$

and the averaged self-section of cross collision rate is

$$
\hat{\sigma}_{S_iS_i} = \frac{\pi}{\hat{x}_{S_i}^2 - \hat{x}_{S_i}}\left[2(\hat{x}_{S_i} - 2)\hat{r_{S_i}^2}\hat{x}_{S_i} + 2(\hat{r}_{S_i}\hat{x}_{S_i})^2\right] \tag{148}
$$

note that $\hat{r^2}_{s_i} = \frac{1}{x_{S_i}}\sum_q r_q^2$ denotes the average of the squared radii, and, in general, $\hat{r_{s_i}^2} \neq (\hat{r}_{S_i})^2$.

For coefficients matrix $\mathbf{C}^{S_i}$ we can use the same collision scaling factor $\eta^{\mathcal{C}}(t_k)$

$$
\mathbf{C}^{S_i}(t_k) = \eta^{\mathcal{C}}(t_k) \odot \mathbf{C}^{S_i}(t_0) \tag{149}
$$

### 5.1.3 Averaged System Equations with Constant Coefficients

System of Eqs. (94) is describing the time evolution the mean value of the number of objects. The system is nonlinear and with time dependent coefficients. For a constant cross-section area and time independent decay rate one can derive a set of nonlinear equations with constant coefficients that are simpler though less accurate. In this case we consider the initial cross-section area to remain constant and we take an average value for the decay rate.

Now let's consider how to average the impacts from the solar cycle activity in period $[t_1, t_1 + T]$, the change of objects due to the decay at time $t_k = t_1 + (k-1)\Delta t$ for node $S_i$

$$dx_{S_i}(t_k) = a_{S_i}(t_k) x_{S_i}(t_k) \Delta t \tag{150}$$

where $a_{S_i}(t_k)$ represents the decay rate at time $t_k$, and the objects remaining in node $S_i$ after $N$ steps is

$$x_{S_i}^{(t_1+N\Delta t)} = x_{S_i}^{(t_1)} \prod_{k=1}^{N} (1 + a_{S_i}^{(t_k)}) \tag{151}$$

Assume that $a_{S_i}$ represents the average decay rate, which is a constant value at any time $t_k$ in period $T$.

$$(1 + a_{S_i} \Delta t)^N = \prod_{k=1}^{N} (1 + a_{S_i}^{(t_k)} \Delta t) \tag{152}$$

then we have

$$a_{S_i} = \left( \left( \prod_{k=1}^{N} (1 + a_{S_i}^{(t_k)} \Delta t) \right)^{1/N} - 1 \right) / \Delta t \tag{153}$$

The resulting set of equations becomes:

$$\hat{\mathbf{X}}(t_{k+1}) = \mathbf{T}(\hat{\mathbf{X}}(t_k)) \hat{\mathbf{X}}(t_k) \tag{154}$$

with the equation per node being:

$$\Delta \hat{x}_{S_i} = a_{S_i} \hat{x}_{S_i} \Delta t + \sum_{S_l \in \mathcal{S}} \sum_{l} b_{S_l S_l}^{S_i} \hat{x}_{S_l}^2 \Delta t + \sum_{S_j \in \mathcal{S}} \sum_{S_k \in \mathcal{S}} \sum_{j} \sum_{\substack{k \\ S_k \neq S_j}} c_{S_j S_k}^{S_i} \hat{x}_{S_j} \hat{x}_{S_k} \Delta t - \sum_{j \in \mathcal{U}_i} a_{S_j}^{S_i} \hat{x}_{S_j} \Delta t \tag{155}$$

Note that the equations are formally identical to the case with variable coefficients but allow a faster propagation as the coefficients are computed once at the start of the simulation.

## 5.2 Asymptotic Evolution Lemma and No-runaway Theorem

**Lemma 2** (Asymptotic Evolution Lemma) For the single-node system with $A(t) \geq A_{\min} > 0$, $b(A) \geq 0$, and decay rate $a(A) \geq a(A_{\min})$, we have

$$\lim_{t \to \infty} A(t) = A_\infty > A_{\min}, \qquad \lim_{t \to \infty} x(t) = 0. \tag{156}$$

*Proof* Given the minimum fragment size $L_c$, the size of newly generated fragments $L_{nf}$ satisfies

$$L_c \leq L_{nf} \leq \sqrt{A} \quad \Rightarrow \quad L_{nf}^2 \leq A. \tag{157}$$

Taking the expectation yields

$$\hat{A}_{nf} = \frac{\mathbb{E}[L_{nf}^2]}{4} \leq \frac{A}{4}. \tag{158}$$

Therefore,

$$\hat{A}_{nf} - A \leq -\frac{3A}{4} < 0. \tag{159}$$

Since $f(A) > 0$ and $K_b > 0$, it follows from Eq. (13) that $\dot{A} < 0$ for $x(t) > 0$.

As $A(t)$ is monotonically decreasing and bounded below by $A_{\min} = L_c^2/4 > 0$, it converges to a finite limit $A_\infty \geq A_{\min}$. Integrating Eq. (13) over $[0, \infty)$ yields

$$A_0 - A_\infty = -\int_0^\infty g(A)x(t)\,dt < \infty \tag{160}$$

where

$$g(A) = K_b(\hat{A}_{nf} - A)A^{17/8}f(A) \leq -K_b\frac{3A}{4}A^{17/8}\left[1 - \left(\frac{L_c}{2\sqrt{A}}\right)^{1.71}\right] \tag{161}$$

define

$$z = K_b\frac{3}{4}A_\infty^{25/8}\left[1 - \left(\frac{L_c}{2\sqrt{A_\infty}}\right)^{1.71}\right] > 0 \tag{162}$$

we have

$$-g(A) \geq z \tag{163}$$

and

$$\infty > A_0 - A_\infty = -\int_0^\infty g(A)x(t)\,dt \geq z\int_0^\infty x(t)\,dt \tag{164}$$

indicating

$$\int_0^\infty x(t)\,dt < \infty \tag{165}$$

To establish the asymptotic behaviour of the fragment population, we consider the population evolution equation in Eq. (6). Assuming $b(A) \geq 0$ and $a(A) \geq a(A_{\min}) = -w$, where $w > 0$, we obtain

$$\dot{x} \geq -wx \tag{166}$$

It follows that, for any $s \geq t \geq 0$,

$$x(s) \geq x(t)e^{-w(s-t)} \tag{167}$$

Integrating over $[t, \infty)$ yields

$$\int_t^\infty x(s)\,ds \geq x(t)\int_t^\infty e^{-w(s-t)}\,ds = \frac{x(t)}{w} \tag{168}$$

Hence,

$$0 \leq x(t) \leq w\int_t^\infty x(s)\,ds \tag{169}$$

Since Eq. (165) establishes that $\int_0^\infty x(s)\,ds < \infty$, with

$$\int_0^\infty x(t)\,dt = \int_0^t x(t)\,dt + \int_t^\infty x(t)\,dt \tag{170}$$

the tail integral satisfies

$$\lim_{t \to \infty} \int_t^\infty x(s)\, ds = 0 \tag{171}$$

Applying the squeeze theorem to Eq. (169), we obtain

$$\lim_{t \to \infty} x(t) = 0 \tag{172}$$

Accordingly, combining Eq. (172) with Eq. (176) yields

$$x(A_\infty) = e^{\int_{A_0}^{A_\infty} P(s)\, ds} \left[ x_0 + \int_{A_0}^{A_\infty} Q(u) e^{-\int_{A_0}^{u} P(s)\, ds} du \right] = 0 \tag{173}$$

by which $A_\infty$ can be solved from

$$\int_{A_0}^{A_\infty} Q(u) e^{-\int_{A_0}^{u} P(s)\, ds} du = -x_0 \tag{174}$$

This indicates that the mean cross-sectional area converges to a limiting value $A_\infty$, which does not necessarily coincide with the minimum cross-sectional area $A_{\min}$. $\square$

**Theorem 2** (No-runaway Theorem) *Under the conditions of Lemma 1, the fragment population remains bounded for all time:*

$$\sup_{t \geq 0} x(t) < \infty. \tag{175}$$

*Proof* Given the general solution of population $x$

$$x(A) = e^{\int_{A_0}^{A} P(s)\, ds} \left[ x_0 + \int_{A_0}^{A} Q(u) e^{-\int_{A_0}^{u} P(s)\, ds} du \right]. \tag{176}$$

where

$$P(A) = \frac{K_b A^{17/8} f(A) - K_c A}{K_b (\hat{A}_{nf} - A) A^{17/8} f(A)}, \qquad Q(A) = -\frac{K_a}{K_b (\hat{A}_{nf} - A) A^{21/8} f(A)} \tag{177}$$

Based on Eq. (161), for any $A_* \in (A_{\min}, A_0]$, the denominators of $P(A)$ and $Q(A)$ are continuous and strictly negative on the compact interval $[A_*, A_0]$. Since their numerators are also continuous, both functions are bounded on this interval. Therefore,

$$\begin{aligned} \sup_{A \in [A_*, A_0]} |P(A)| = \bar{P} < \infty \\ \sup_{A \in [A_*, A_0]} |Q(A)| = \bar{Q} < \infty \end{aligned} \tag{178}$$

$$\left| \int_{A_0}^{A} Q(u) e^{-\int_{A_0}^{u} P(s)\, ds}\, du \right| \leq \bar{Q}(A_0 - A) e^{\bar{P}(A_0 - A)}. \tag{179}$$

Then, substituting into Eq. (176), we obtain

$$\begin{aligned} |x(A)| &\leq e^{\bar{P}(A_0 - A)} \left[ |x_0| + \bar{Q}(A_0 - A) e^{\bar{P}(A_0 - A)} \right] \\ &\leq e^{\bar{P}(A_0 - A_*)} \left[ |x_0| + \bar{Q}(A_0 - A_*) e^{\bar{P}(A_0 - A_*)} \right] < \infty. \end{aligned} \tag{180}$$

$\square$

**Acknowledgements.** This work is partially supported by the ESA-funded projects PERSEO - A Percolation Theory of the Space Environment, Co-Sponsored Research Agreement No. 4000148601/25/NL/GLC, and SOLERO - Solar Power Satellite vs the Space Environment, Co-Sponsored Research Agreement No. 4000144200/24/NL/MGu. The authors would like to thank Emma Stevenson and Stijn Lemmens from the ESA Space Debris Office for valuable discussions.

## Declarations